\documentclass[11pt]{article}
\usepackage[a4paper,margin=2.3cm]{geometry}
\usepackage[T1]{fontenc}
\usepackage[utf8]{inputenc}
\usepackage{mathptmx}
\usepackage[scaled=0.92]{helvet}
\DeclareMathAlphabet{\mathcal}{OMS}{cmsy}{m}{n}
\usepackage{microtype}
\usepackage{amsmath,amssymb}
\usepackage{booktabs}
\usepackage{array}
\usepackage{multirow}
\usepackage{graphicx}
\usepackage[table]{xcolor}
\usepackage[numbers,sort&compress]{natbib}
\usepackage{caption}
\usepackage{placeins}
\usepackage{float}
\usepackage{authblk}
\usepackage{titlesec}
\usepackage{hyperref}
\hypersetup{colorlinks=true,linkcolor=black,citecolor=blue!50!black,urlcolor=blue!50!black}

\newcommand{\ctjem}{CT-JEM}
\newcommand{\tapjepa}{TAP-JEPA}

\newcommand{\KL}{\mathrm{KL}}
\newcommand{\E}{\mathbb{E}}
\newcommand{\Rglob}{\mathcal{R}_{\mathrm{global}}}
\newcommand{\Rglobw}{\widetilde{\mathcal{R}}_{\mathrm{global}}}
\newcommand{\Rstruct}{\mathcal{R}_{\mathrm{struct}}}
\newcommand{\Lalign}{\mathcal{L}_{\mathrm{align}}}
\newcommand{\qbar}{\bar q}
\newcommand{\XS}{X_S}
\newcommand{\XT}{X_T}

\newcommand{\best}[1]{\textbf{#1}}

\newcommand{\sig}{$^\ast$}
\newcommand{\vci}[2]{\begin{tabular}[c]{@{}c@{}}#1\\[-3pt]{\scriptsize\color{gray}#2}\end{tabular}}

\newcommand{\up}{\,$\uparrow$}
\newcommand{\dn}{\,$\downarrow$}
\newcommand{\yes}{$\checkmark$}
\newcommand{\no}{{\color{gray}--}}
\definecolor{worsecol}{HTML}{F6D3D0}
\definecolor{bettercol}{HTML}{D3E5FA}
\newcommand{\worse}[1]{\cellcolor{worsecol}#1}
\newcommand{\better}[1]{\cellcolor{bettercol}#1}

\titlespacing*{\section}{0pt}{2.6ex plus .6ex minus .3ex}{1.2ex plus .2ex}
\titlespacing*{\subsection}{0pt}{2.0ex plus .5ex minus .2ex}{0.8ex plus .2ex}
\titlespacing*{\paragraph}{0pt}{1.4ex plus .4ex minus .2ex}{0.8em}

\title{Acquisition-Physics-Defined Joint-Embedding Multi-View Learning for 3D Computed Tomography}

\author[1,2,*]{Fabian~Drexel}
\author[1]{Maren~Frederike~Stumpf}
\author[1]{Xiufeng~Yang}
\author[1,2]{Louca~Malerba}
\author[3,4,5]{Somesh~Mehra}
\author[1]{Sebastian~Ziegelmayer}
\author[2,6,7]{Daniel~Rueckert}
\author[1,6]{Lisa~Adams}
\author[1,3,4,5,8]{Keno~Bressem}
\affil[1]{Department of Diagnostic and Interventional Radiology, Klinikum rechts der Isar, TUM University Hospital,
School of Medicine and Health, Technical University of Munich, Munich, Germany}
\affil[2]{Chair for AI in Healthcare and Medicine, Technical University of Munich (TUM) and TUM University Hospital,
Munich, Germany}
\affil[3]{Institute for Artificial Intelligence in Medicine (IKIM), University Hospital Essen (AöR), Essen, Germany}
\affil[4]{National Center for Tumor Diseases West, Essen, Germany}
\affil[5]{Medical Data Science in Oncology, German Cancer Research Center, Heidelberg, Germany}
\affil[6]{Munich Center for Machine Learning (MCML), Munich, Germany}
\affil[7]{Department of Computing, Imperial College London, London, UK}
\affil[8]{Institute of Interventional and Diagnostic Radiology and Neuroradiology, University Hospital Essen, Essen,
Germany}
\affil[*]{Corresponding author: \href{mailto:fabian.drexel@tum.de}{fabian.drexel@tum.de}}
\date{}

\begin{document}
\maketitle
\vspace{-1.2cm}

\begin{abstract}
\noindent
Many clinical questions in 3D computed tomography (CT) concern focal findings in a single organ, so the token representations of an encoder matter as much as scan-level summaries.
Standard self-supervised CT encoder objectives focus on training token-level representations by predicting masked content from surrounding context. Because surrounding context cannot reliably predict focal findings, these objectives provide little token-level training signal for them.
We introduce \ctjem{}, a joint-embedding multi-view (JEM) objective for CT, which aligns unmasked or moderately masked view pairs of a scan at the token level, so a finding provides a training signal wherever both views provide information about it. 
Because view invariances determine what an encoder learns, \ctjem{} defines views by CT acquisition physics. Views preserve physical scale and orientation and differ in appearance only through paired reconstructions of the same scan or simulated acquisition changes. 
We pretrain a ViT-B on 142,326 public CT volumes and compare it with VoxelFM and \tapjepa{} using frozen-backbone probing. At the token level, \ctjem{} leads in the abdomen (organ Dice 0.514 vs. 0.402 and 0.322, voxel-level lesion average precision 0.535 vs. 0.202 and 0.383), while chest results are mixed.
At the scan level, \ctjem{} achieves the highest macro AUPRC for abdominal findings (0.711 vs. 0.643 and 0.684), the highest external chest transfer (macro AUROC 0.773 vs. 0.752 for both), and the most consistent predictions across real reconstructions. 
Ablations show that acquisition-physics-defined view differences carry most of the learning signal and that moderate masking works best.
Token-level multi-view alignment with acquisition-physics-defined views provides a principled basis for 3D medical image encoders that learn focal findings alongside general anatomy and remain consistent across acquisition changes.
\end{abstract}

\section{Introduction}
\label{sec:intro}

Frozen encoders for 3D computed tomography (CT) are becoming a shared starting point for chest and abdominal tasks
\citep{voxelfm2026,xu2025threedino,spectre2025,gatopoulos2026coralbay,pai2025ctfm,drexel2026tapjepa,trinh2026radjepa,blankemeier2024merlin,hamamci2024ctrate,colipri2025}.
Many clinical questions concern a finding of a few centimeters in size within one organ, so the quality of the individual
token representations matters as much as a scan-level summary. The self-supervised objectives behind many previous encoders, from contrastive
and restorative learning to self-distillation and masked prediction, were initially developed for natural images and carry their key assumptions into the CT domain. 
Self-distillation in the style of DINO and iBOT
\citep{caron2021dino,zhou2022ibot,oquab2024dinov2,simeoni2025dinov3}, the basis of most recent image-only trained CT
encoders, asks a crop- or image-level token to agree across augmented views and trains the patch tokens by masked prediction
within one view, often with many additional terms required for stability. Agreement across views is thus requested from the summary of a
crop, and what its tokens keep and ignore follows from the interplay of these terms. Masked prediction, in
self-distillation as in image space \citep{he2022mae} or in latent space with joint-embedding predictive
architectures (JEPA) \citep{assran2023ijepa}, rewards content that the
surrounding context predicts, and a focal finding is content that the context does not predict
\citep{drexel2026tapjepa}.

\begin{figure}[t]
  \centering
  \includegraphics[width=\linewidth]{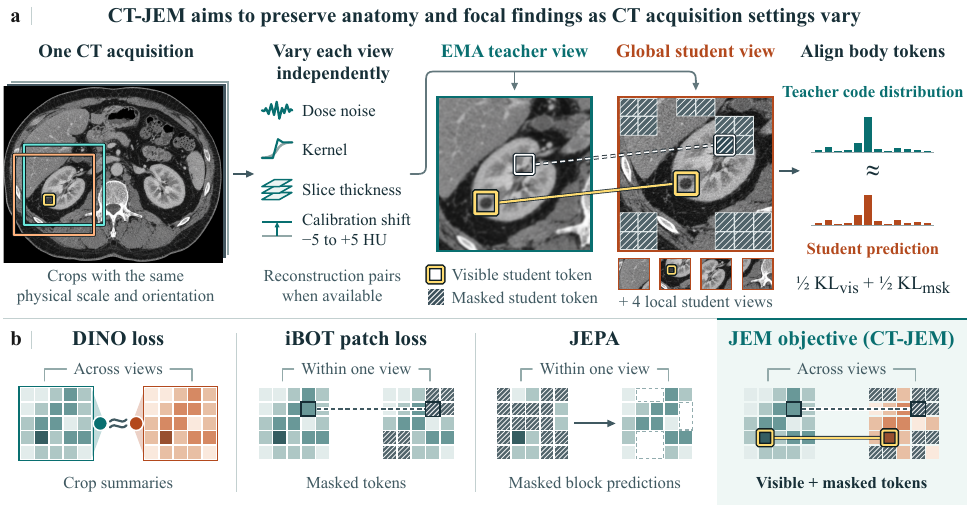}
  \caption{\textbf{\ctjem{} pretraining and its difference from related objectives.}
    (a) A teacher view and student views are cropped from one acquisition at the same physical scale and
    perturbed independently. The student predicts the code distribution of the teacher for every shared body token,
    visible or masked, so a focal lesion that both views show (gold) also contributes to the loss directly.
    (b) Related objectives differ in where they request agreement. DINO \citep{caron2021dino} compares crop
    summaries across views and iBOT \citep{zhou2022ibot} predicts masked tokens within one view, as combined in
    VoxelFM \citep{voxelfm2026}. JEPA \citep{assran2023ijepa} predicts the embeddings of masked blocks within one
    view, as in \tapjepa{} \citep{drexel2026tapjepa}. The JEM objective \citep{seitzer2026jem} of \ctjem{} matches
    visible and masked tokens across views. App.~Fig.~\ref{fig:views} shows the view sets in detail.}
  \label{fig:overview}
\end{figure}

The multi-view InfoMax principle starts from a different question. A representation is rewarded for the information
that two views of the same image share \citep{bachman2019amdim,tian2020contrastive}, so the construction of the views
defines what is kept and what is ignored \citep{tian2020makes}. The joint-embedding multi-view method JEM \citep{seitzer2026jem} recently derived a single
patch-level student--teacher objective from this principle. For every token that two independently transformed views share, the student
predicts the category assigned to it by the teacher from among several thousand learned categories, called codes in this
work, and two regularizers prevent collapse. The objective trains every view-matched token directly and has no image-level term (Fig.~\ref{fig:overview}b).
It performs well without masking \citep{seitzer2026jem}, so its learning signal is not limited to content that the
context predicts. Its derivation specifies where knowledge about the data enters, namely in the views. 

With agreement requested from every token, the views decide what every token is trained to ignore. In CT, intensities are
calibrated measurements in Hounsfield units (HU). The contrast changes, histogram shifts, and random intensity windows
that many CT encoders use as intensity augmentation \citep{xu2025threedino,spectre2025,gatopoulos2026coralbay,voxelfm2026}
alter the value assigned to a tissue, so, in a token-level multi-view InfoMax objective, they would ask every token to be invariant to
changes in tissue density. Size and side are diagnostic in CT, so random rescaling and flips would remove important information. Two images of the same tissue
differ legitimately only through the acquisition specifics such as reconstruction kernel or slice thickness, and CT archives hold real examples of varying reconstructions of one acquisition. Acquisition physics can therefore provide a principled definition of views from this CT-domain perspective.

This work introduces \ctjem{}, a token-level self-supervised method for 3D CT that instantiates the physics-defined multi-view learning principle for this calibrated imaging modality (Fig.~\ref{fig:overview}). It pairs the JEM objective with data assumptions derived from CT acquisition physics. Views lie on one token grid at a fixed physical scale and orientation, and they differ through
real reconstruction pairs and through perturbations of slice thickness, kernel, dose, and HU calibration in the range of real acquisitions. 
The losses use only tokens inside the body, and masking is kept at a moderate level, so that
focal findings can be learned where both views provide information on them. A vision transformer of base size (ViT-B) \citep{dosovitskiy2021vit} pretrained on 142,326 public CT volumes is compared with VoxelFM \citep{voxelfm2026} and \tapjepa{} \citep{drexel2026tapjepa}, recent image-only trained CT encoders representing the two dominant families of self-supervised learning (SSL): DINO-style self-distillation and JEPA latent prediction. 
Under frozen-backbone probing, \ctjem{} leads at the token level in the abdomen (organ Dice 0.514 vs. 0.402 and 0.322, voxel-level lesion average precision (AP) 0.535 vs. 0.202 and 0.383), while chest results are mixed with smaller differences. At the scan level, it matches VoxelFM on in-distribution chest findings and achieves the highest macro area under the precision--recall curve (AUPRC) for abdominal findings (0.711 vs. 0.643 and 0.684), the highest transfer to an external chest cohort (macro area under the receiver operating characteristic curve (AUROC) 0.773 vs. 0.752 for both), and the most consistent predictions across real reconstructions of held-out scans. Ablations show that acquisition-physics-defined view differences carry most of the learning signal and that moderate masking works best. An analysis of the training objective at the level of the learned codes shows that they reflect anatomy rather than acquisition parameters, and that most pathology tokens share their discrete code with healthy tissue.

\section{Related work}
\label{sec:related}

On natural images, self-distillation combines an image-level loss across augmented views with a masked patch-level
loss \citep{caron2021dino,zhou2022ibot,oquab2024dinov2,simeoni2025dinov3}, and masked prediction reconstructs hidden
content in image space or in latent space \citep{he2022mae,assran2023ijepa}. Related patch-level methods predict
cluster or codebook assignments of masked patches \citep{darcet2025capi,gidaris2024moca}. JEM \citep{seitzer2026jem}
derives a purely patch-level objective with discrete targets from the multi-view InfoMax bound
\citep{bachman2019amdim,tian2020contrastive,federici2020mib,tsai2021selfsup}, and in multi-view objectives the choice
of views determines what is learned \citep{tian2020makes}. 

Earlier image-only 3D CT encoders used contrastive and restorative pretraining
\citep{zhou2021modelsgenesis,tang2022swinunetr,wu2024voco,pai2025ctfm}. Recent ones adapt the two families above,
DINO-style self-distillation in VoxelFM \citep{voxelfm2026}, TAP-CT \citep{tapct2025} and CoralBay
\citep{gatopoulos2026coralbay}, in 3DINO for CT and magnetic resonance imaging \citep{xu2025threedino} and, combined
with report alignment, in SPECTRE \citep{spectre2025}, and JEPA latent prediction in
\tapjepa{} \citep{drexel2026tapjepa} and Rad-JEPA~3D \citep{trinh2026radjepa}. 
Finding-level information is otherwise
sought through report supervision in vision--language models
\citep{blankemeier2024merlin,hamamci2024ctrate,colipri2025} and through organ-level representations in HOST-CT
\citep{ziegelmayer2026hostct} and OrganLens \citep{ge2026organlens}. \ctjem{} uses images alone and keeps the token
as the unit of learning.

Together with these underlying objectives, CT encoders adopt typical augmentations, which decide what a representation is asked to
ignore.
Self-supervised CT methods replace the color
augmentations of natural images with synthetic intensity operations, such as contrast and histogram changes, random
intensity windows, smoothing, sharpening, and noise
\citep{xu2025threedino,spectre2025,voxelfm2026,gatopoulos2026coralbay}. Some of these resemble changes in kernel and dose, while others alter the value that a tissue receives.
In this context, reconstruction kernel and slice thickness can shift certain quantitative CT measurements such as the emphysema index
\citep{gierada2010emphysema,bartel2011emphysema}, and physics-based data augmentation was studied for the generalization of a supervised nodule classifier \citep{omigbodun2019physics}.
In restorative pretraining for medical images, the choice of corruption was found to shift frozen features between anatomy and lesions \citep{baruah2026target}.

In DINO-style objectives, agreement across augmentations is requested from the crop- or image-level
token, because the patch-level loss of iBOT, where it is used, compares a masked student token with the teacher
token of the same augmented view \citep{zhou2022ibot,oquab2024dinov2}. \ctjem{} requests agreement across views at the token level and
therefore restricts the view differences to what varies between acquisitions of an unchanged patient, combining real paired reconstructions from clinical archives with physics-based perturbations (Sec.~\ref{sec:ctjem}).

\section{Method}
\label{sec:method}

\subsection{Objective}
\label{sec:jem}

\ctjem{} uses a token-level multi-view InfoMax objective \citep{seitzer2026jem} in which a student network processes view $\XS$ and an exponential moving average (EMA) teacher processes view $\XT$ of the same image. Because both views lie on one token grid, each student token $i$ in the overlap corresponds to a single teacher token $m(i)$. At each supervised depth, a small head on the backbone maps each token to a probability distribution over $K=4096$ learned categories, called codes in our work, with the most probable category being the top-1 code. Training learns these codes without predefined categories by requiring the student prediction $q_i$ to match the teacher target $p_{m(i)}$ across view differences. The code heads are used only during training and in Sec.~\ref{sec:codes} for objective analysis, while all downstream probes read the backbone tokens directly. By the data processing inequality, the information that a student representation $R$ shares with the teacher codes $T$ is bounded by the information shared between the two views \citep{seitzer2026jem},
\begin{equation}
  I(\XS;\XT)\;\ge\;I(R;T)\;\ge\;
  \underbrace{I(\XT;T)}_{\text{anti-collapse}}
  \;-\;\underbrace{\E\,\KL\big(p(T\mid\XT)\,\Vert\,q(T\mid\XS)\big)}_{\text{alignment}} .
  \label{eq:bound}
\end{equation}
The training objective follows from this bound by combining an alignment loss with two regularizers \citep{seitzer2026jem}. The alignment loss $\Lalign$ computes the Kullback--Leibler (KL) divergence from $p_{m(i)}$ to $q_i$ across both visible and masked tokens in the overlap. To prevent all tokens in a view from collapsing onto the same representation, the structural regularizer $\Rstruct$ trains a learned projection of the final student tokens to reproduce the token-to-token cosine similarities of early teacher layers. The global regularizer $\Rglob$ estimates the negative mutual information $-\hat I(X;T\mid S)$ between the image and the assigned code at a given grid position. Letting $s$ index positions (slots) in the view grid, $w_s$ denote their share of tokens, $\qbar_s$ denote the mean of $q$ over tokens at slot $s$, and $\qbar=\sum_s w_s\qbar_s$, this regularizer decomposes as (App.~\ref{app:impl}),
\begin{equation}
  \Rglob \;=\; \underbrace{H(T\mid X,S)}_{\text{confidence}}
  \;+\;\underbrace{\KL(\qbar\,\Vert\,u)}_{\text{spread}}
  \;+\;\underbrace{\textstyle\sum_s w_s\,\KL(\qbar_s\,\Vert\,\qbar)}_{\text{position}}\;-\;\log K ,
  \label{eq:rglob}
\end{equation}
where $u$ is the uniform distribution. Together, these terms encourage confident code assignments, uniform code usage across a batch, as measured by the number of effective codes, $\exp H(\qbar)$, and code usage that does not depend on position within the view.

\subsection{Acquisition-physics-defined multi-view learning}
\label{sec:ctjem}

Calibrated volumetric imaging violates the assumptions of natural-image view construction because intensities encode
physical measurements, spatial scale and orientation carry diagnostic meaning, and empty air always surrounds the body in the scan.
\ctjem{} derives its view construction and the restriction of the losses to body tokens from these constraints, keeps masking moderate, and rebalances the global regularizer to enable stable training on CT (App.~Table~\ref{tab:jemdiff}).

\paragraph{Token grid and body tokens.} Each volume is resampled to $1\times1\times1.5$\,mm and divided into tokens of $16\times16\times10$ voxels ($16\times16\times15$\,mm). From each acquisition, we extract two view sets, each drawn from its own 160--224\,mm super crop centered on a random body voxel. Every view set contains a teacher view and a global student view of $8^3$ tokens ($128\times128\times120$\,mm), along with four local student views of $4^3$ tokens.  
Placing all views at integer token offsets ensures that each student token in the overlap maps to one teacher token (App.~Fig.~\ref{fig:views}a). No view is rescaled or flipped, so the physical scale and orientation remain fixed, and 3D axial rotary position embeddings (RoPE) \citep{su2024roformer} encode token coordinates relative to the super crop, which is shared by teacher and student. Because empty air outside the patient carries no anatomical information and would otherwise dominate the overall token pool, a token counts as a body token only if at least half of its voxels lie inside the body mask, and the alignment loss, both regularizers, and all code statistics operate on body tokens alone.

\paragraph{Multi-view construction.}
By Eq.~\eqref{eq:bound}, a token property that changes independently between two views cannot be predicted by the student, so the alignment loss rewards codes that ignore it. Let $\phi$ denote a diagnostic property of a token, such as its mean attenuation or the size of a structure, $\Delta_{\text{view}}(\phi)$ denote the magnitude of its change between views of the
same tissue, and $\Delta_{\text{diag}}(\phi)$ the magnitude of a clinically relevant
difference between diagnoses. The view perturbations should then satisfy the heuristic design rule
\begin{equation}
  \Delta_{\text{view}}(\phi)\;\ll\;\Delta_{\text{diag}}(\phi).
  \label{eq:budget}
\end{equation}
Because views must still differ in appearance to prevent trivial identity mapping that can lead to considerable performance drops in this multi-view setting \citep{seitzer2026jem}, \ctjem{} restricts view differences to the physical variations that occur between acquisitions of an unchanged patient. 
When an acquisition has a real reconstruction pair verified by image matching (CT-RATE reconstructions and NLST alternate series), the teacher reads one reconstruction, and the global student reads the other with probability 0.5. Every view, including the teacher view, also receives independent HU-space perturbations modeling slice thickness (a 1--5\,mm box filter), reconstruction kernel (Gaussian blur or unsharp masking), dose noise (additive noise matching the scan noise power spectrum at 25--100\% simulated dose), and a global calibration offset bounded by $5$\,HU in magnitude per view. As the only perturbation applied to the calibrated intensity itself, the selected global offset magnitude is motivated by Eq.~\eqref{eq:budget} and based on previous scanner calibration tolerance selections for water \citep{cropp2013ctnumber}, while kernel bounds and noise caps are calibrated on real reconstruction pairs and measured scan noise (App.~\ref{app:impl}). Each perturbed view is then mapped to three fixed windows for lung, soft tissue, and bone so that HU values preserve their physical meaning.

\paragraph{Masking.}
For a masked token, the KL-optimal prediction averages the teacher distribution over all tissue states compatible with the visible context, thereby rewarding typical anatomy and suppressing focal findings that the context cannot predict \citep{drexel2026tapjepa}.  
\ctjem{} therefore keeps masking moderate so that visible-token alignment also provides a direct training signal for focal findings.
Moderate masking is possible because the multi-view objective also trains visible tokens and depends less on masked prediction than the objectives discussed above \citep{seitzer2026jem}. 
In \ctjem{}, half of the student views are masked, covering 45\% of body tokens in a global view using 3D blocks of two to three tokens per side and 30\% of body tokens in a local view at random. Visible and masked alignment losses receive equal weight. Both losses are averaged per view. Because fewer tokens are masked than visible, a single masked token still weighs more than a visible one, so equal weights retain the contextual regularization from masked tokens while visible tokens supply half of the alignment signal.

\paragraph{Global regularizer.}
Under unit weights for the three terms of Eq.~\eqref{eq:rglob}, the default setting \citep{seitzer2026jem}, the codebook collapsed within 1,000 training steps on CT data (App.~\ref{app:stability}). As in previously investigated no-EMA regimes \citep{seitzer2026jem}, \ctjem{} counters this failure mode by downweighting confidence and upweighting spread and position invariance in $\Rglobw=0.5\,H(T\mid X,S)+1.5\,\KL(\qbar\,\Vert\,u)+1.5\sum_s w_s\,\KL(\qbar_s\,\Vert\,\qbar)$, and by smoothing the slot marginals $\qbar_s$ with an EMA from step 20,000 onward. With $\Rglobw$, the model maintains between 3,770 and 4,040 effective codes from step 5,000 through the end of training.

\paragraph{Objective and model.}
Using stop-gradient teacher probabilities, the alignment loss at depth $d$ for view type $c$ (global or local) is
$\Lalign^{d,c}=0.5\,\overline{\KL}_{\text{vis}}+0.5\,\overline{\KL}_{\text{msk}}$, the means over the visible and the
masked student body tokens in the overlap, and the objective is
\begin{equation}
  \mathcal{L}=\sum_{d\in\{4,8,12\}}\lambda_d\Big[\sum_c\omega_c\Lalign^{d,c}+\beta_g(t)\,\Rglobw^{d}\Big]
  +\beta_s(t)\,\Rstruct ,
  \label{eq:loss}
\end{equation}
with depth weights $\lambda=(0.25,0.25,1)$, crop weights $\omega_{\text{global}}=0.2$ and $\omega_{\text{local}}=0.8$, and scheduled weights $\beta_g(t)$ and $\beta_s(t)$ \citep{seitzer2026jem}. Code heads attach after blocks 4, 8, and 12, while $\Rstruct$ compares final student tokens against the patch embedding and blocks 4 and 8 of the teacher. The backbone is a 3D ViT-B (12 blocks, width 768, four registers, no class token) with a convolutional patch embedding over the three input windows. After pretraining, only the teacher backbone is retained, producing a single 768-dimensional token per $16\times16\times15$\,mm.
App.~\ref{app:impl} provides further detailed information on all settings.

\section{Experimental setup}
\label{sec:setup}

\paragraph{Pretraining.} We pretrained \ctjem{} on five public datasets (App.~Table~\ref{tab:data}). CT-RATE \citep{hamamci2024ctrate} and NLST \citep{nlst2011} cover the chest, Merlin \citep{blankemeier2024merlin} covers the abdomen and pelvis, and AbdomenAtlas~3.0 mini \citep{bassi2025radgpt} and CancerVerse \citep{li2026cancerverse} cover abdominal and oncologic CT. All dataset splits are by patient where a dataset provides patient identifiers and by study or case otherwise, and every held-out evaluation scan and its near-duplicates are excluded from the pretraining pool (App.~\ref{app:protocols}). The pretraining pool contains 142,326 volumes from 120,637 scans of 74,286 patients, studies or cases according to the identifiers available in each dataset. An additional 41,480 alternate NLST reconstructions enter only as members of reconstruction pairs (App.~\ref{app:impl}). We trained the model for 125,000 steps at a batch size of 1,024 on 16 NVIDIA H200 GPUs in 445 GPU-hours, and we evaluated the final EMA teacher checkpoint at step 125,000.

\paragraph{Comparators.}
We compared \ctjem{} with two recent 3D CT encoders trained via image-only SSL, so that performance differences from multimodal SSL or supervised extensions do not confound the evaluations. VoxelFM \citep{voxelfm2026}, evaluated with its public weights, is a 3D ViT (12 blocks, width 864) with 14\,mm tokens trained with DINO, iBOT and KoLeo objectives on 34 public collections of head and neck, chest and abdominal CT. \tapjepa{} \citep{drexel2026tapjepa} is a ViT-B with 24\,mm tokens trained by JEPA latent prediction on four of the five datasets used here with roughly 3.6 times the compute of \ctjem{}. 
Because each encoder was trained independently with different datasets, token sizes, and compute budgets (App.~Table~\ref{tab:data}), this comparison benchmarks overall performance rather than isolating the training objective. All three encoders were pretrained on 114,000 to 142,000 CT volumes/studies, including CT-RATE, NLST, and Merlin. For the abdominal token-level benchmarks, AbdomenAtlas patients appear in the pretraining pools of \ctjem{} and \tapjepa{}, and collections aggregated inside AbdomenAtlas, including the RSNA Abdominal Traumatic Injury CT dataset \citep{rudie2024ratic} and TotalSegmentator \citep{wasserthal2023totalsegmentator}, appear in VoxelFM. CancerVerse patients appear in the pretraining pool of \ctjem{} alone, and \tapjepa{} saw 727 of the 916 AbdomenAtlas test scans without labels in pretraining. App.~\ref{app:exposure} repeats the AbdomenAtlas analyses on scans unseen by
\tapjepa{} and the ReXGroundingCT analyses on scans from the CT-RATE validation split.

\begin{table}[b]
\centering\footnotesize
\caption{\textbf{Token-level evaluation} on held-out test scans of AbdomenAtlas (Atlas), CancerVerse (CV), and ReXGroundingCT (ReX). The targets are lesions in AbdomenAtlas and CancerVerse and chest findings in ReXGroundingCT. Organ Dice (mean over 16 AbdomenAtlas organs), voxel AP (voxel-level average precision of the lesion or finding probability, called lesion AP and finding AP in the text), and detection (sensitivity for lesions or findings averaged over 0.5, 1, 2, 4, and 8 false-positive (FP) components per scan) come from dense linear probes scored on identical canonical voxels. Within-organ AUROC is that of a logistic regression between the tokens of a lesion type or finding family and the other tokens of the same organ, for three AbdomenAtlas organs and as the mean over six CancerVerse lesion types and nine ReXGroundingCT finding families (App.~Table~\ref{tab:e2t-full}). Tokens measure 16\,mm for \ctjem{} and the randomly initialized ViT-B (Random init), 14\,mm for VoxelFM and 24\,mm for \tapjepa{}. \sig{}~The paired bootstrap 95\% CI of the difference to \ctjem{} excludes 0 (not computed for the two means). Best values are in bold. $^{\ddagger}$\tapjepa{} reaches at most 3.6 false positives per scan on AbdomenAtlas, and its sensitivity at 4 and 8 is held at the value reached.}
\label{tab:token}
\setlength{\tabcolsep}{2.45pt}
\begin{tabular}{@{}lc@{\hspace{9pt}}ccc@{\hspace{9pt}}ccc@{\hspace{9pt}}ccccc@{}}
\toprule
 & Organ & \multicolumn{3}{c}{Voxel AP\up} & \multicolumn{3}{c}{Detection\up} & \multicolumn{5}{c}{Within-organ AUROC\up} \\
\cmidrule(r{7pt}){3-5}\cmidrule(r{7pt}){6-8}\cmidrule{9-13}
Encoder & Dice\up & Atlas & CV & ReX & Atlas & CV & ReX & kidney & liver & pancreas & CV & ReX \\
\midrule
Random init & 0.026\sig & 0.005\sig & 0.039\sig & 0.017\sig & 0.005\sig & 0.009\sig & 0.015\sig & 0.695\sig & 0.580\sig & 0.593\sig & 0.630 & 0.576 \\
VoxelFM & 0.402\sig & 0.202\sig & 0.442\sig & \best{0.124} & 0.126\sig & 0.141\sig & 0.172\sig & 0.810\sig & 0.860\sig & 0.690\sig & 0.742 & \best{0.771} \\
\tapjepa{} & 0.322\sig & 0.383\sig & 0.470\sig & 0.094\sig & 0.160$^{\ddagger}$\sig & \best{0.312} & \best{0.245}\sig & 0.811\sig & 0.822\sig & 0.688\sig & 0.717 & 0.728 \\
\textbf{\ctjem{} (ours)} & \best{0.514} & \best{0.535} & \best{0.608} & 0.123 & \best{0.244} & 0.309 & 0.208 & \best{0.895} & \best{0.880} & \best{0.768} & \best{0.788} & 0.766 \\
\bottomrule
\end{tabular}
\end{table}

\paragraph{Evaluation.} We froze all encoders, standardized their final token features per channel, and trained identical probes. 
For scan-level findings, we trained attention and pooling probes \citep{drexel2026tapjepa,colipri2025} on CT-RATE (18 findings, 3,002 test volumes) and Merlin-30 (30 abdominal findings, 5,082 test scans) and selected the probe of each encoder by validation macro AUPRC (App.~\ref{app:protocols}). We tested external transfer on RAD-ChestCT \citep{draelos2021radchest} (16 mapped findings, 3,630 scans) by applying each encoder's CT-RATE probe directly without retraining.
We scored the probes using AUROC and AUPRC as macro-averages over findings. 
At the token level, linear probes segmented organs and lesions on held-out AbdomenAtlas and CancerVerse scans and segmented nine families of chest findings, from airway changes to opacities and nodules, on held-out ReXGroundingCT scans \citep{rexgroundingct2025}.
Organs were scored by the Dice coefficient, and lesions and findings by voxel-level average precision (AP) and by
detection sensitivity at fixed numbers of false positives per scan. 
 For within-organ discrimination, logistic regression separated tokens of a lesion type or finding family from other tokens of the same organ. Within-organ AUROC was computed on each encoder's own token grid. Dense predictions were evaluated on the same canonical voxels. Prediction consistency was measured on real reconstruction pairs of held-out CT-RATE patients. We computed 95\% confidence intervals (CIs) and paired differences using percentile bootstraps over samples (patient groups for CancerVerse, studies for Merlin, and cases for AbdomenAtlas), calling a difference significant when its paired 95\% CI excludes zero. Per-finding and per-lesion-type comparisons are reported without adjustment for multiple testing (App.~\ref{app:protocols}).

\enlargethispage{0.5\baselineskip}
\paragraph{Ablations.} We ablated the view differences and masking in 20,000-step runs at a batch size of 1,024 on a fixed subset of 25,000 acquisitions (App.~\ref{app:ablation-runs}). All runs shared the same random seed and data order. We scored these runs with monitoring probes whose token-level lesion AP is not comparable to the voxel-level AP in Table~\ref{tab:token} (App.~\ref{app:guards}). Because bootstrapping resamples test data and does not capture training randomness, we count an ablation effect only when its paired 95\% CI excludes zero and exceeds the difference between two random seeds of the reference run.

\section{Results}
\label{sec:results}

\subsection{Token-level evaluation}
\label{sec:dense}

\begin{figure}[t]
  \centering
  \includegraphics[width=\linewidth]{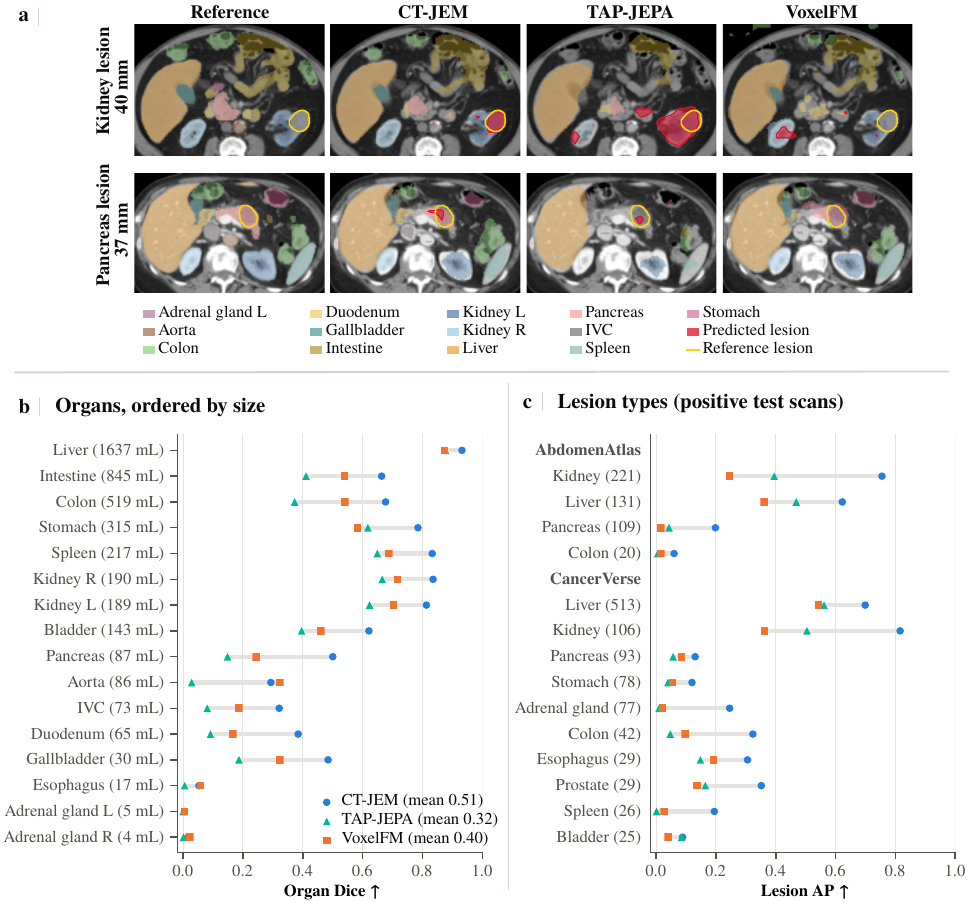}
  \caption{\textbf{Dense linear probes on frozen tokens.} (a) Predictions on two AbdomenAtlas test scans outside the
pretraining sets of \ctjem{} and \tapjepa{}, selected by a fixed rule (App.~\ref{app:protocols}). The first column
shows the reference organs and the lesion outline (yellow), and the remaining columns show the organ labels and lesion region predicted by each encoder. Image credit information is given in App.~\ref{app:imagecredits}. 
(b) Organ Dice for the 16 AbdomenAtlas organs, ordered by
median organ volume (IVC, inferior vena cava). (c) Lesion AP per lesion type for the AbdomenAtlas and CancerVerse
types with at least 20 positive test scans (scan counts in brackets).}
  \label{fig:qual}
\end{figure}

\paragraph{Dense linear probes.} \ctjem{} reached a mean organ Dice of 0.514 on AbdomenAtlas, compared with 0.402 for VoxelFM and 0.322 for \tapjepa{} (Table~\ref{tab:token}). Lesion AP was 0.535 on AbdomenAtlas and 0.608 on CancerVerse for \ctjem{}, compared with 0.202 and 0.442 for VoxelFM and 0.383 and 0.470 for \tapjepa{} (all differences significant). Refitting the probes shifted lesion AP by up to 0.045 without changing the encoder ranking (App.~\ref{app:protocols}). \ctjem{} achieved the highest Dice on every organ except the aorta, esophagus, and adrenal glands, which no encoder resolved well, and the highest lesion AP across all 14 lesion types with at least 20 positive test scans (Fig.~\ref{fig:qual}). On AbdomenAtlas, detection sensitivity was 0.244 for \ctjem{}, 0.126 for VoxelFM and 0.160 for \tapjepa{}. On CancerVerse, sensitivity was 0.309 for \ctjem{}, 0.141 for VoxelFM and 0.312 for \tapjepa{}, with no significant difference between \ctjem{} and \tapjepa{}. On ReXGroundingCT chest findings, finding AP was 0.123 for \ctjem{}, 0.124 for VoxelFM and 0.094 for \tapjepa{}, with detection sensitivities of 0.208, 0.172 and 0.245. For lesions smaller than 10\,mm, detection sensitivity was at most 0.04 for all encoders on both AbdomenAtlas and ReXGroundingCT (App.~Table~\ref{tab:froc-size}). Restricting evaluation to the 189 AbdomenAtlas test scans unseen by \tapjepa{} yielded margins between \ctjem{} and \tapjepa{} in organ Dice, lesion AP and detection sensitivity that were at least as large as on the full test set (App.~\ref{app:exposure}), and evaluating VoxelFM with its native input did not change these conclusions (App.~\ref{app:native}).

\begin{table}[t]
\centering\footnotesize
\caption{\textbf{Scan-level evaluation.} Macro AUROC and AUPRC on the test sets with 95\% bootstrap CIs below the values. Every encoder gets the same probe grid on standardized final tokens, selected on validation data. For RAD-ChestCT, the CT-RATE probe of each encoder is applied unchanged. Consistency is measured on 1,432 real reconstruction pairs of held-out CT-RATE acquisitions as the mean absolute shift of the percentile rank of a scan between the two reconstructions, averaged over 18 findings, and as the share of flipped binary decisions (all measures in App.~Table~\ref{tab:robust}). \sig{}~The paired 95\% CI of the difference to \ctjem{} excludes 0. The best value is in bold.}
\label{tab:scan}
\setlength{\tabcolsep}{3.6pt}
\begin{tabular}{@{}lcccccc@{\hspace{9pt}}cc@{}}
\toprule
 & \multicolumn{2}{c}{CT-RATE (18 findings)} & \multicolumn{2}{c}{RAD-ChestCT (external)} & \multicolumn{2}{c}{Merlin-30 (abdomen)} & \multicolumn{2}{c}{Reconstruction pairs} \\
\cmidrule(lr){2-3}\cmidrule(lr){4-5}\cmidrule(lr){6-7}\cmidrule(l){8-9}
Encoder & AUROC\up & AUPRC\up & AUROC\up & AUPRC\up & AUROC\up & AUPRC\up & Rank shift\dn & Flips (\%)\dn \\
\midrule
VoxelFM & \vci{\best{0.865}}{0.858--0.872} & \vci{0.623}{0.604--0.643} & \vci{0.752\sig}{0.746--0.758} & \vci{0.509\sig}{0.501--0.520} & \vci{0.842\sig}{0.831--0.852} & \vci{0.643\sig}{0.629--0.665} & 5.80\sig & 4.34\sig \\
\tapjepa{} & \vci{0.852\sig}{0.845--0.859} & \vci{0.604\sig}{0.585--0.624} & \vci{0.752\sig}{0.746--0.758} & \vci{0.516\sig}{0.508--0.527} & \vci{\best{0.865}}{0.855--0.874} & \vci{0.684\sig}{0.670--0.706} & 4.17\sig & 3.35\sig \\
\textbf{\ctjem{} (ours)} & \vci{0.862}{0.855--0.869} & \vci{\best{0.629}}{0.612--0.650} & \vci{\best{0.773}}{0.768--0.779} & \vci{\best{0.541}}{0.532--0.552} & \vci{\best{0.865}}{0.856--0.874} & \vci{\best{0.711}}{0.697--0.731} & \best{3.23} & \best{2.46} \\
\bottomrule
\end{tabular}
\end{table}

\paragraph{Within-organ discrimination.} Positive and negative tokens come from the same organ in scans positive for the target lesion or finding. Pooling out-of-fold scores across scans allows comparisons across patients, scanners and protocols. Positive tokens are defined on each encoder's token grid (App.~Table~\ref{tab:e2t-tokens}), where a randomly initialized ViT-B reached an AUROC of 0.58 to 0.70 (Table~\ref{tab:token}). A position-only classifier using token coordinates inside the organ reached at most 0.56 on the three AbdomenAtlas organs and up to 0.81 on single lung finding families (App.~Table~\ref{tab:position}). On AbdomenAtlas, \ctjem{} reached AUROCs of 0.895 for kidney lesions, 0.880 for liver lesions and 0.768 for pancreatic lesions, compared with 0.810, 0.860 and 0.690 for VoxelFM and 0.811, 0.822 and 0.688 for \tapjepa{} (all differences significant). On CancerVerse, mean AUROC across six lesion types was 0.788 for \ctjem{}, 0.742 for VoxelFM and 0.717 for \tapjepa{}. In the lung, mean AUROC across nine finding families was 0.766 for \ctjem{}, 0.771 for VoxelFM and 0.728 for \tapjepa{}. VoxelFM exceeded \ctjem{} by 0.03 to 0.04 on atelectasis or consolidation and on ground glass. On emphysema, VoxelFM was 0.06 higher with canonical input and 0.03 lower with native input. \ctjem{} scored higher on micronodules, bronchiectasis and nodules, though these differences were not significant (App.~Table~\ref{tab:e2t-full}).

\subsection{Scan-level findings and consistency across reconstructions}
\label{sec:scan}

Scan-level probes pool the frozen final tokens of a volume. On CT-RATE (Table~\ref{tab:scan}), \ctjem{} and VoxelFM performed similarly (macro AUROC 0.862 vs. 0.865, AUPRC 0.629 vs. 0.623, differences not significant) and both exceeded \tapjepa{} (AUROC 0.852, AUPRC 0.604, both differences significant). On the external RAD-ChestCT cohort, \ctjem{} reached a macro AUROC of 0.773 compared with 0.752 for both comparators, and an AUPRC of 0.541 compared with 0.516 for \tapjepa{} and 0.509 for VoxelFM (all differences significant). On Merlin-30, \ctjem{} achieved the highest macro AUPRC (0.711 vs. 0.684 for \tapjepa{} and 0.643 for VoxelFM), matched \tapjepa{} in AUROC (0.865) and exceeded VoxelFM (0.842, per-finding results in App.~Table~\ref{tab:merlin-labels}). Per finding, \ctjem{} scored highest on cardiomegaly, pericardial effusion, and hiatal hernia across both chest cohorts, while VoxelFM scored highest on emphysema, bronchiectasis, and lung nodules across both chest cohorts and on interlobular septal thickening on CT-RATE (App.~Table~\ref{tab:ctrate-labels}).

\paragraph{Consistency across real reconstructions.}
\label{sec:robust}

Because two reconstructions of the same acquisition depict the same patient at the same moment, a probe should assign them identical scores. We scored both members of 1,432 reconstruction pairs from 1,192 held-out CT-RATE patients using each encoder's CT-RATE probe (Table~\ref{tab:scan}). All but two pairs differed in kernel, and 968 also differed in voxel spacing. \ctjem{} predictions changed least. Its mean percentile rank shift for a finding was 3.23 points, compared with 4.17 for \tapjepa{} and 5.80 for VoxelFM, and 2.46\% of its binary outputs flipped at a prevalence-matched threshold, compared with 3.35\% and 4.34\%. Comparing tokens at identical physical coordinates across 200 pairs (App.~Table~\ref{tab:robust}), the nearest neighbor in the paired reconstruction was the exact same point in 99.90\% of cases for \ctjem{}, 99.72\% for \tapjepa{} and 92.5\% for VoxelFM, with linear centered kernel alignment (CKA) \citep{kornblith2019cka}, a similarity index between two sets of features that equals 1 for identical representations, of 0.996, 0.977, and 0.947.

\subsection{Ablation of view differences and masking}
\label{sec:ablations}

\begin{table}[t]
\centering\footnotesize
\caption{\textbf{Ablation of view differences and masking} (runs of 20,000 steps, held-out test data). The reference row gives the values of the reference run and, in brackets, the difference of a second seed. The other rows give differences to the reference run and are shaded when the paired 95\% bootstrap CI excludes 0 and the difference exceeds the seed difference (red worse, blue better). Within-organ AUROC is the mean over nine ReXGroundingCT finding families (lung) and over three AbdomenAtlas organs (abdomen). The probes use final encoder layer tokens (App.~\ref{app:guards}), with CV for CancerVerse, and AP is their token-level lesion AP. The CIs resample patients (lung) or cases (abdomen) for the within-organ columns and scans, CT-RATE volumes or reconstruction pairs for the other columns. Code agr.\ is the share of tokens with the same top-1 code in two real reconstructions of a held-out scan (300 pairs). $^{\ddagger}$Dose noise is also added to a view for which no other perturbation is drawn, so without it about a fifth of the views carry no perturbation. $^{\dagger}$80\% of student views, 65\% or 50\% of tokens, weights 0.2 and 0.8 for visible and masked tokens.}
\label{tab:ablations}
\setlength{\tabcolsep}{2.4pt}
\begin{tabular}{@{}lccccccc@{}}
\toprule
 & \multicolumn{2}{c}{Within-organ AUROC\up} & \multicolumn{4}{c}{Probes\up} & \\
\cmidrule(lr){2-3}\cmidrule(lr){4-7}
 & lung & abdomen & organ Dice & AP Atlas & AP CV & CT-RATE & Code agr.\up \\
\midrule
\ctjem{} reference & 0.744\,{\tiny($-$.002)} & 0.815\,{\tiny($-$.001)} & 0.408\,{\tiny($-$.011)} & 0.182\,{\tiny($-$.020)} & 0.463\,{\tiny($-$.004)} & 0.785\,{\tiny($+$.004)} & 0.810\,{\tiny($+$.004)} \\
\midrule
\multicolumn{8}{@{}l}{\emph{Views}} \\
no pairs or perturbations & \worse{$-$0.040} & \worse{$-$0.094} & \worse{$-$0.225} & \worse{$-$0.155} & \worse{$-$0.171} & \worse{$-$0.015} & \worse{$-$0.394} \\
no reconstruction pairs & $-$0.002 & 0.000 & $-$0.004 & \worse{$-$0.021} & $-$0.002 & $+$0.003 & \worse{$-$0.134} \\
no thickness perturbation & \worse{$-$0.006} & $+$0.004 & $+$0.009 & $+$0.005 & \better{$+$0.019} & \better{$+$0.007} & 0.000 \\
no kernel perturbation & \worse{$-$0.004} & $-$0.004 & $-$0.008 & $-$0.015 & $-$0.005 & $+$0.002 & \worse{$-$0.005} \\
no dose noise$^{\ddagger}$ & \worse{$-$0.019} & \worse{$-$0.051} & \worse{$-$0.091} & \worse{$-$0.121} & \worse{$-$0.090} & $-$0.004 & \worse{$-$0.086} \\
unperturbed teacher & $-$0.003 & 0.000 & \worse{$-$0.019} & $-$0.003 & $+$0.002 & $-$0.002 & \worse{$-$0.050} \\
\midrule
\multicolumn{8}{@{}l}{\emph{Masking}} \\
no masking & \worse{$-$0.018} & \worse{$-$0.015} & \worse{$-$0.019} & \worse{$-$0.069} & \worse{$-$0.017} & $-$0.003 & \better{$+$0.014} \\
masked weight 0.1 & \worse{$-$0.008} & 0.000 & 0.000 & \worse{$-$0.024} & \better{$+$0.015} & \worse{$-$0.007} & \better{$+$0.036} \\
heavy masking$^{\dagger}$ & \worse{$-$0.026} & \worse{$-$0.068} & \worse{$-$0.090} & \worse{$-$0.128} & \worse{$-$0.119} & \worse{$-$0.016} & \worse{$-$0.053} \\
\bottomrule
\end{tabular}
\end{table}

Without reconstruction pairs and perturbations, the views differ only by crop and mask. Organ Dice then fell from
0.408 to 0.183 and the token-level lesion AP from 0.182 to 0.027 on AbdomenAtlas and from 0.463 to 0.293 on
CancerVerse
(Table~\ref{tab:ablations}). Within-organ AUROC fell by 0.040 in the lung and by 0.094 in the abdomen. Code agreement
across two real reconstructions of a held-out scan fell from 0.810 to 0.416. Removing only the reconstruction pairs
lowered code agreement to 0.676 and changed no other metric by more than 0.021.

Removing either the slice-thickness or the kernel perturbation changed no metric by more than 0.02. Without the slice-thickness perturbation, CancerVerse lesion AP rose by 0.019 and CT-RATE AUROC by 0.007, while within-organ AUROC in the lung fell by 0.006 and code agreement did not change. Removing dose noise lowered organ Dice by 0.091, AbdomenAtlas lesion AP by 0.121 and code agreement by 0.086, accounting for 40\% to 54\% of the drop in organ Dice and within-organ AUROC seen when all view differences are removed. Because dose noise is applied to 84\% of views, removing it leaves roughly one fifth of all views unperturbed, so part of this drop reflects view pairs with no appearance difference. Dose noise also reduces single-view lesion visibility most frequently. In at least one of two views, it lowered the voxel-level contrast-to-noise ratio below 3 for 37\% of AbdomenAtlas lesions and 45\% of CancerVerse lesions that started at 3 or higher, while leaving their mean contrast unchanged (App.~\ref{app:lesionbudget}). Leaving the teacher unperturbed lowered organ Dice by 0.019 and code agreement by 0.050, with no change in within-organ AUROC.

Without masking, within-organ AUROC fell by 0.018 in the lung and by 0.015 in the abdomen, and AbdomenAtlas lesion AP fell by 0.069. Heavier masking (following the natural-image default \citep{seitzer2026jem}) lowered every metric, reducing organ Dice by 0.090 and AbdomenAtlas lesion AP by 0.128. Reducing the masked-token weight to 0.1 lowered AbdomenAtlas lesion AP by 0.024 while raising CancerVerse lesion AP by 0.015 and code agreement by 0.036.

\subsection{Depth of the readout}
\label{sec:depth}

Alignment and the global regularizer act on the code heads after blocks 4, 8 and 12 with weights of 0.25, 0.25 and 1, whereas the structural regularizer acts on the final tokens alone (Eq.~\ref{eq:loss}). Because each depth receives a different combination of loss terms, we probed the residual stream after blocks 4 and 8 using the same protocols as the final tokens (App.~Table~\ref{tab:depth}). Block 8 tokens outperformed the final tokens on AbdomenAtlas lesion AP (0.599 vs. 0.535) and Merlin-30 macro AUPRC (0.722 vs. 0.711) at nearly identical organ Dice (0.520 vs. 0.514). Final tokens remained the most consistent across reconstructions, with a mean rank shift of 3.23 compared with 3.68 for block 8 and 4.59 for block 4.

\subsection{Training objective analysis}
\label{sec:codes}

\begin{figure}[t]
  \centering
  \includegraphics[width=\linewidth]{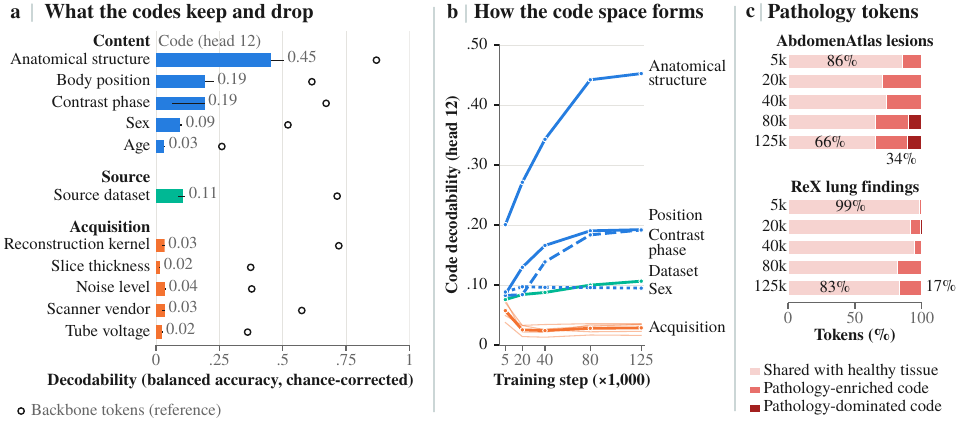}
  \caption{\textbf{Training objective analysis.} (a) Chance-corrected balanced accuracy with which the top-1 code of
a single token predicts a property of the token or of its scan, as a mean over datasets. Bars show the head at depth 12, lines the range over
the three heads, and open circles the final backbone tokens. (b) The same readout at depth 12 over training, with thin lines for the acquisition properties and a thick
line for their mean. (c) Lesion tokens of AbdomenAtlas and finding tokens of ReXGroundingCT (ReX), by their top-1 code at depth 12. A code with at least 30 tokens is pathology-dominated if pathology
tokens make up at least half of them and pathology-enriched if their share is at least ten times their base rate in
the cohort. All other codes count
as shared with healthy tissue.}
  \label{fig:codes}
\end{figure}

Because the alignment loss and global regularizer act solely on the 4,096 learned codes (Sec.~\ref{sec:jem}), the codes reveal which image properties the objective explicitly rewards, whereas backbone probes also capture information retained without direct reward. Following  the confidence term of Eq.~\eqref{eq:rglob}, the trained heads at step 125,000 produced sharp assignments with a mean entropy of 1.02 nats (equivalent to a uniform choice over roughly three of the 4,096 codes, compared with 8.32 nats for a uniform distribution) and a mean top-1 probability of about 0.7 on AbdomenAtlas tokens (App.~Table~\ref{tab:health}, App.~\ref{app:codes-extra}). We therefore analyze the top-1 code of each token. On within-organ discrimination, reading the 16 largest code probabilities exceeded the top-1 code by at most 0.03 AUROC (App.~Table~\ref{tab:ladder}).

We measured how accurately a single token's top-1 code predicts token- and scan-level properties on unperturbed pretraining scans (Fig.~\ref{fig:codes}a, App.~Table~\ref{tab:code-meta}). Body position is the cranio-caudal level of a token in 60\,mm bins relative to the lung base, which differs from the grid-relative position penalized by Eq.~\eqref{eq:rglob}. For all other properties, tokens were class-balanced within body-location cells (App.~\ref{app:protocols}). At depth 12, chance-corrected balanced accuracy was 0.45 for anatomical structure, 0.19 for body position, 0.19 for contrast phase and 0.09 for sex. Across reconstruction kernel, slice thickness, noise level, scanner vendor, and tube voltage, mean accuracy across datasets ranged from 0.01 to 0.04 at every depth (0.00 to 0.05 on individual datasets), whereas final backbone tokens predicted these properties at 0.36 to 0.72 (0.12 to 0.96 on individual datasets). From block 4 to the final tokens, this accuracy fell for 10 of the 12 pairs of acquisition property and dataset, while it held for body position and rose for contrast phase and sex. Source dataset at matched body position was predicted at 0.11 from the codes and 0.71 from the backbone tokens. Pooling codes across an entire scan revealed more acquisition signal. A classifier on the scan-level top-1 code histogram reached 0.56 and 0.57 for kernel and up to 0.89 for vendor, in most cases exceeding a control trained on the body locations covered by the scan (App.~Table~\ref{tab:scanhist}).

Across training checkpoints, mean accuracy for the five acquisition properties fell from 0.06 at step 5,000 to 0.03 at step 20,000 and stayed flat, while anatomical structure rose from 0.20 to 0.45 and body position and contrast phase each rose from 0.08 to 0.19 over the full run (Fig.~\ref{fig:codes}b). Under the monitoring probes (App.~Table~\ref{tab:health}), organ Dice progressed from 0.420 at step 20,000 to 0.505 at step 40,000 and 0.511 at step 125,000, while AbdomenAtlas token-level lesion AP rose from 0.146 to 0.359 and 0.382 across the same steps, peaking at 0.415 at step 100,000.

We grouped pathology tokens (AbdomenAtlas lesion tokens and ReXGroundingCT finding tokens at least half filled by an annotation) by their top-1 code (Fig.~\ref{fig:codes}c). At step 125,000, 66\% of lesion tokens and 83\% of finding tokens fell into codes shared with healthy tissue, where pathology tokens occur at less than ten times their cohort base rate. The remaining tokens fell into 31 to 50 pathology-enriched codes per head or into two pathology-dominated codes for kidney lesions, which captured 10\% of AbdomenAtlas lesion tokens at depth 12 (App.~Fig.~\ref{fig:gallery}). At step 5,000, 86\% of lesion tokens and 99\% of finding tokens had shared codes, and the two pathology-dominated codes emerged between steps 40,000 and 80,000. Because no lesion smaller than 10\,mm fills half of a 16\,mm token, the half-token rule selects larger lesions, and those lesions shared codes less frequently (App.~\ref{app:codes-extra}). Within-organ AUROC declined progressively along each code head, from 0.79 to 0.80 on backbone tokens to 0.68 to 0.71 on the 256-dimensional head bottleneck, 0.63 to 0.65 on the 16 largest code probabilities and 0.61 to 0.63 on the top-1 code (App.~Table~\ref{tab:ladder}).

\section{Discussion}
\label{sec:discussion}

A single token-level objective with views defined by acquisition physics was sufficient to train a 3D CT encoder that outperformed VoxelFM and \tapjepa{} on abdominal organ and lesion segmentation. Trained on large-scale public data in 445 GPU-hours, this ViT-B also produced the most consistent predictions across real reconstructions and matched or exceeded both comparators at the scan level.

Most recent image-only CT encoders rely on DINO-style self-distillation or latent masked prediction \citep{voxelfm2026, tapct2025,gatopoulos2026coralbay,drexel2026tapjepa,trinh2026radjepa}. DINO-style methods enforce view invariance only on a crop- or image-level summary token while training patch tokens via within-view masked prediction \citep{zhou2022ibot,oquab2024dinov2}, and latent prediction relies on masked prediction alone \citep{assran2023ijepa}. With the JEM objective \citep{seitzer2026jem}, \ctjem{} instead aligns spatially matched tokens across two independently perturbed views, whether visible or masked (Fig.~\ref{fig:overview}b).  A focal finding therefore also produces a direct training signal wherever both views provide information on it, even though the surrounding context cannot predict it \citep{drexel2026tapjepa}. While other CT encoders also apply smoothing, sharpening, and noise for augmentations in general \citep{xu2025threedino,spectre2025,gatopoulos2026coralbay}, \ctjem{} leverages these perturbations at the token level within physically grounded bounds, pairs real reconstructions of the same acquisition, and omits operations that remap HU values beyond calibration bounds or change scale and laterality.

\ctjem{} led clearly in the abdomen, whereas \ctjem{} and VoxelFM performed similarly in the chest at both token and scan levels. Per-finding comparisons pointed to a split by pathology type. VoxelFM scored higher on density-defined lung findings, including ground glass and atelectasis or consolidation at the token level and emphysema at the scan level, and also on bronchiectasis and lung nodules at the scan level. \ctjem{} scored higher at the scan level on cardiomegaly, pericardial effusion, and hiatal hernia, which depend on anatomical size and position, two properties that its views preserve. In contrast, invariance to the kernel, slice thickness, and noise could impact fine-density statistics that are more important for density-defined lung findings such as emphysema \citep{gierada2010emphysema,bartel2011emphysema}, though our token-level ablations do not confirm this. Removing kernel or slice-thickness perturbations shifted within-organ AUROC on these lung families by at most 0.02, and removing dose noise lowered it (App.~Table~\ref{tab:ablfam}). Testing this effect at full training length and at the scan level remains of interest for further investigation.

\ctjem{}, trained with views defined by acquisition physics, gave the most consistent predictions across different reconstructions. Because hospitals and scanners vary in acquisition properties such as reconstruction kernel and slice thickness, unstable finding scores can alter clinical decisions for an unchanged patient. At a prevalence-matched threshold, \ctjem{} flipped 43\% fewer binary predictions between real reconstruction pairs than VoxelFM and 27\% fewer than \tapjepa{}.

Ablations confirmed that physics-defined view differences drove both representation quality and robustness. When views differed only by crop and mask, organ Dice dropped by more than half, AbdomenAtlas lesion AP nearly collapsed, and code agreement across real reconstructions fell from 81\% to 42\%. 
Removing real reconstruction pairs reduced code agreement and changed no accuracy metric by more than 0.021, indicating that the calibrated perturbations built the representation, whereas real pairs tightened robustness. 
Among the perturbations, dose noise had the largest impact, even though it frequently reduced voxel-level lesion contrast-to-noise ratio in one view, indicating the multi-view approach's finding-level robustness to voxel-level disturbances. In masked restorative pretraining, added noise likewise improved frozen features for lesion segmentation \citep{baruah2026target}.
Masking played a secondary role, with moderate masking outperforming both unmasked training and heavier masking. 

Single settings also moved accuracy between tasks. Without the slice-thickness perturbation, CancerVerse lesion AP and CT-RATE AUROC rose by 0.019 and 0.007 at unchanged code agreement, and a weight of 0.1 for masked tokens raised CancerVerse lesion AP by 0.015 and lowered AbdomenAtlas lesion AP by 0.024. These effects are small and differ in sign between tasks, but they mark the strength of
single perturbations and the weights of masked tokens as tuning settings for specific target-task performance, such as lesion segmentation or the classification of findings. 
Beyond used and ablated augmentations, further non-diagnostic acquisition factors, such as tube voltage and reconstruction algorithm, could be interesting additional candidates for view perturbation, using real pairs where available and calibrated simulations elsewhere.

Single-token top-1 codes discarded kernel, slice thickness, and noise while retaining anatomy, body position, and contrast phase, as the InfoMax bound predicts \citep{seitzer2026jem,tian2020makes}. The scanner vendor signature was nearly absent from the codes (0.03) despite not being simulated, plausibly because vendor differences reach a token mainly through the kernel and noise texture. Tube voltage was also absent (0.02), which our perturbations do not fully explain because voltage-driven HU shifts can exceed $\pm5$\,HU \citep{cropp2013ctnumber}. Sex and source dataset, which remain constant across views, were three times as decodable from the codes (0.09 and 0.11). Residual acquisition signal still accumulates across an entire scan, allowing a scan-level code histogram to identify kernel and vendor well above chance (App.~Table~\ref{tab:scanhist}).

Because the code heads act as a training bottleneck, work together with the structural regularizer, and no loss term removes unused features from the backbone \citep{seitzer2026jem}, the backbone tokens can retain more information than the codes, similar to projection heads in contrastive learning \citep{chen2020simclr}.
Acquisition properties therefore remained linearly decodable from the final tokens, although paired reconstructions reached a linear CKA of 0.996 and the most stable probe outputs.
This gap is expected from the composition of the pretraining data. Acquisition settings are tied to protocols and sites, and thus to source datasets that both views of a scan share, so the views cannot fully remove them. Accordingly, the tokens also separated the source datasets at matched body position, and the decodability of one property varied widely between datasets (App.~Table~\ref{tab:code-meta}). Physics-defined views thus make tokens consistent across acquisition perturbations without completely erasing a dataset's acquisition signature.

Because the spread term enforces nearly uniform code usage across a batch, codes allocate capacity according to tissue-property frequency, and rare pathology tokens receive few dedicated codes. Two-thirds of AbdomenAtlas lesion tokens shared their top-1 code with healthy tissue, and at depth 12 only kidney lesions formed pathology-dominated codes. Roughly half of the lesion signal lost between backbone tokens and top-1 codes disappeared in the head bottleneck before discrete assignment. Lesion representations in the backbone still came from pretraining, as a random backbone performed far worse and removing view differences reduced abdominal within-organ AUROC by 0.094. Predicting codes that agree across views at three depths, together with the structural regularizer, may explain why the backbone tokens preserve finer distinctions than the discrete codes themselves.

Acquisition properties disappeared from the codes by step 20,000, when the codes had reached 60\% of their final accuracy for anatomical structure (Fig.~\ref{fig:codes}b) and organ Dice and AbdomenAtlas lesion AP stood at 82\% and 38\% of their final values, and pathology-dominated codes emerged between steps 40,000 and 80,000. The codes thus dropped acquisition first, gained frequent anatomy second, and rare pathology last.
Three refinements follow for pathology. A larger codebook or a non-uniform target for code usage could give rare pathology more code capacity, smaller tokens could capture findings below 10\,mm, and a readout that combines block 8 tokens with the final tokens could recover additional lesion detail.

This study has limitations. Because we compared against published checkpoints, the three encoders differ in pretraining data, token size, and compute, so our results compare complete systems under identical evaluation protocols rather than isolated objectives. Each encoder saw other patients from the source datasets of some test cohorts (Sec.~\ref{sec:setup}), although AbdomenAtlas gains held on scans unseen by \tapjepa{} and RAD-ChestCT is external to all three models. Merlin and AbdomenAtlas lack patient identifiers, so bootstrap intervals resampled studies and cases, treating repeat scans of a single patient as independent. Most ReXGroundingCT test scans come from a subset capping annotations at three instances per finding, a limit reached by 29\% of findings, so unannotated instances count as false positives and lower absolute scores across all models. Within-organ discrimination fixes the organ, but not the token position within it, and position alone separated several lung findings. Ablations ran within a reduced-scale 20,000-step schedule and did not test other typical CT intensity augmentations, the HU calibration offset, or the structural regularizer. Code analyses used pretraining scans and top-1 codes, comparing the top-16 code probabilities only on within-organ discrimination. Finally, we trained a single model at a single scale, and no encoder reliably detected findings below 10\,mm at matched false-positive rates (App.~Table~\ref{tab:froc-size}).

\section{Conclusion}
\label{sec:conclusion}
\ctjem{} shows that a single token-level multi-view objective with acquisition-physics-defined views trains a 3D CT encoder that learns strong focal-finding features alongside general anatomy at the token level, remains competitive at the scan level, and stays consistent across real reconstructions. By removing crop- or image-level summaries and reliance on heavily masked predictions, the approach makes token-level agreement across views explicit and provides a pathway for learning context-unpredictable focal findings. The training objective analysis shows that most pathology tokens still share discrete codes with healthy tissue, pointing to the need for further refinements, such as codebook capacity for rare findings and finer token grids.

Self-supervised learning in 3D medical imaging has largely adopted image-level summaries, masked prediction components, and augmentation strategies from popular natural-image approaches. Clinical tasks, however, often depend on focal findings that span only a few tokens and are unpredictable from the unmasked context, and uncontrolled augmentations can alter diagnostic content. Starting from the token and defining views based on acquisition physics addresses this mismatch. Because this approach requires only repeated reconstructions or a physical acquisition model, it can extend beyond CT to other calibrated imaging modalities in which representations must preserve focal findings while remaining consistent across acquisition changes.
\label{end:main}

\section*{Acknowledgments}
The authors gratefully acknowledge the scientific support and HPC resources provided by the Erlangen National High
Performance Computing Center (NHR@FAU) of the Friedrich-Alexander-Universität Erlangen-Nürnberg (FAU) under the NHR
project ``AI-BAY-HEALTH -- Clinical Data Curation \& MRI-Pathology''.

The authors thank the providers of the public datasets used in this work, namely CT-RATE
\citep{hamamci2024ctrate}, ReXGroundingCT \citep{rexgroundingct2025}, the National Lung Screening Trial
\citep{nlst2011}, whose images were obtained from The Cancer Imaging Archive \citep{nlst2013tcia,clark2013tcia},
Merlin \citep{blankemeier2024merlin}, AbdomenAtlas~3.0 \citep{bassi2025radgpt,li2024abdomenatlas}, CancerVerse
\citep{li2026cancerverse} and RAD-ChestCT \citep{draelos2021radchest}. Merlin was provided by the Stanford Center
for Artificial Intelligence in Medicine and Imaging (AIMI) and used under the Stanford University School of Medicine
Merlin Abdominal CT Dataset Research Use Agreement for personal, non-commercial research use.

\section*{Funding}
This work was supported through the Bavarian AI Foundation Model Initiative, funded by the Bavarian State Ministry of
Science and the Arts (StMWK), and by the Wilhelm Sander-Stiftung, Munich, Germany (grant 2025.013.1). The responsibility for the content of this publication lies with the authors. The funders had no role in
study design, data collection, data analysis and interpretation, or the writing of the manuscript.

\section*{Data availability}
All datasets used in this study are public and available from their providers under the respective data use
agreements. No new data were collected.

\section*{Author contributions}
All authors contributed to the conception and design of the study. FD developed the methodology, implemented the software, conducted the experiments and analyses, and wrote the original draft of the manuscript. MFS, XY, LM, and SM critically reviewed and revised the manuscript. SZ and DR contributed to project supervision and critically revised the manuscript. LA and KB secured funding, contributed to project supervision, and critically revised the manuscript. All authors read and approved the final manuscript.

\section*{Ethics statement}
This study used only public, de-identified datasets under their data use agreements.

\section*{Use of artificial intelligence}
An LLM (Claude, Anthropic) was used for drafting and editing text. The authors reviewed and verified all content and
take full responsibility for it.

\bibliographystyle{ctjem}
\bibliography{references}

\clearpage
\appendix
\FloatBarrier
\section{Implementation details}
\label{app:impl}
\begin{figure}[!htbp]
  \centering
  \includegraphics[width=\linewidth]{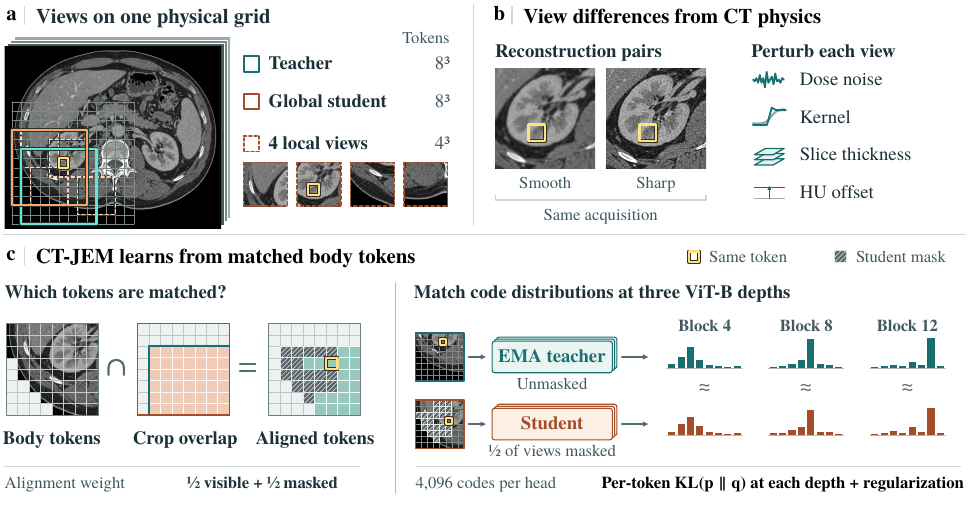}
  \caption{\textbf{View sets, view differences, and aligned tokens.}
    (a) One of the two view sets sampled per acquisition. Integer token offsets give every
    student token in the overlap one corresponding teacher token (gold).
    (b) Views differ through reconstruction pairs, when available, and through four perturbations applied
    independently to every view in HU.
    (c) Alignment uses the student tokens that overlap the teacher view and lie inside the body. Half of the student
    views are masked. At blocks 4, 8 and 12, the student matches the teacher's distribution over 4,096 codes for
    visible and masked tokens with equal weight.}
  \label{fig:views}
\end{figure}

Fig.~\ref{fig:views} shows the view sets and the aligned tokens in detail, and Tables~\ref{tab:impl}
and~\ref{tab:impl2} list the settings of the reported model.

\begin{table}[!htbp]
\centering\footnotesize
\caption{\textbf{\ctjem{} settings of the reported model, part 1.} Input, views, perturbations and masking.}
\label{tab:impl}
\setlength{\tabcolsep}{4pt}
\renewcommand{\arraystretch}{1.08}
\begin{tabular}{@{}p{3.3cm}p{11.6cm}@{}}
\toprule
\multicolumn{2}{@{}l}{\emph{Input and views}} \\
Grid, input & int16 HU on $1\times1\times1.5$\,mm; three fixed windows as channels, each mapped linearly to $[0,1]$:
 lung $[-1350,150]$, soft tissue $[-160,240]$, bone $[100,2000]$ HU \\
Tokens & $16\times16\times10$ voxels ($16\times16\times15$\,mm); body token: $\ge50\%$ of its voxels in the body mask \\
View sets & 2 per sample, each from its own super crop (cube of 160--224\,mm centered on a random body voxel) \\
Views per set & teacher $8^3$ tokens (never masked); global student $8^3$; 4 local students $4^3$; random integer
 token offsets; minimum overlap with the teacher 30\% (global) / 50\% (local) of the student's body tokens; at most
 10 placement draws, then a smaller shift; views with fewer than 16 (global) / 8 (local) overlapping body tokens are
 left out of the alignment loss \\
Reconstruction pairs & with $p=0.5$ when a verified pair exists: teacher reads one member, global student the other,
 each local student either; decided once per loaded acquisition; body tokens from the common body of both members
 (pairs with less than 25\% common body are used as single scans); realized in 14.6\% of view sets \\
\midrule
\multicolumn{2}{@{}p{14.9cm}@{}}{\emph{Perturbations} (independent per view incl.\ teacher; in HU before windowing;
 order thickness, kernel, noise, offset; noise is added when no operation is drawn)} \\
Slice thickness & $p=0.3$; fractional $z$ box filter of width $\sim U(1,5)$\,mm, applied only where it exceeds the
 native slice thickness (realized in 26\% of views) \\
Kernel & $p=0.5$; in-plane Gaussian blur with $\sigma\sim U(0,0.9)$\,mm or unsharp masking (Gaussian of 1\,mm) with
 amount $\sim U(0,1.8)$, half each \\
Dose & $p=0.8$; simulated dose $d$ log-uniform in $[0.25,1]$; added noise $\sigma_{\text{add}}=\sigma_{\text{pre}}
 \sqrt{1/d-1}$, shaped by the scan's in-plane noise power spectrum (after the kernel step) and its slice-to-slice
 correlation; total noise $\sigma\le\max(\sigma_{\text{pre}},69\,\text{HU})$, 69\,HU being the 99th percentile of
 real scans (realized in 84\% of views; mean added $\sigma$ 17.6\,HU) \\
HU offset & $p=0.5$; $\pm5$\,HU, no gain \\
\midrule
\multicolumn{2}{@{}l}{\emph{Masking} (student views only)} \\
& $p=0.5$ per student view; global: 45\% of body tokens (exactly, rounded) in 3D multi-blocks of 2--3 tokens per
 side (cyclic shift); local: 30\% of body tokens at random; learned mask token (initialized to zero) replaces the patch embedding \\
\bottomrule
\end{tabular}
\end{table}

\begin{table}[!htbp]
\centering\footnotesize
\caption{\textbf{\ctjem{} settings of the reported model, part 2.} Model, objective, optimization and compute.}
\label{tab:impl2}
\setlength{\tabcolsep}{4pt}
\renewcommand{\arraystretch}{1.08}
\begin{tabular}{@{}p{3.3cm}p{11.6cm}@{}}
\toprule
\multicolumn{2}{@{}l}{\emph{Model}} \\
Backbone & 3D ViT-B: 12 blocks, width 768, 12 heads, MLP ratio 4, pre-norm, LayerScale $10^{-5}$, drop path 0.1,
 4 registers, no class token; Conv3d patch embedding (kernel = stride = $10\times16\times16$ voxels) \\
Position & 3D axial RoPE on the token coordinates of the super crop, shared by teacher and students, scaled by $2/8$
 (base 100; 10 rotation pairs per axis of each 64-d head, 4 dimensions unrotated); registers carry no position; at
 inference, coordinates are local to each $8^3$ window \\
Code heads & depths 4, 8, 12: LayerNorm (final norm at 12) $\to$ MLP $768\to2048\to2048\to256$ $\to$
 $\ell_2$-normalization $\to$ linear to 4,096 logits; $\tau=0.1$ for student and teacher; no centering or Sinkhorn \\
Structure heads & $g_k$ for $k\in\{0,4,8\}$: MLP $768\to2048\to2048\to1024$ on the final student tokens; teacher
 targets $h_k$ after block $k$ ($k=0$: patch embedding), LayerNorm (LN) without affine parameters \\
Initialization & truncated normal (std 0.02); registers $\mathcal N(0,0.02^2)$; mask token zero \\
Teacher & EMA of backbone and heads; momentum $0.992\to1.0$ (cosine) \\
\midrule
\multicolumn{2}{@{}l}{\emph{Objective}} \\
Alignment & per depth and view type: $0.5\,\overline{\KL}_{\text{vis}}+0.5\,\overline{\KL}_{\text{msk}}$ over student
 body tokens overlapping the teacher; mean per view, then over views; crop weights global 0.2, local 0.8; depth
 weights 0.25 / 0.25 / 1 \\
$\Rglob$ & Eq.~\eqref{eq:rglob} on all student body tokens of the step (summed across GPUs); slots: 512 global and
 64 local positions; term weights $0.5:1.5:1.5$; from step 20k, $\qbar_s=0.8\,\text{EMA}+0.2\,\text{batch}$
 (momentum 0.99, gradient through the batch estimate at full weight) \\
$\Rstruct$ & pairs $i\neq j$ of overlapping body tokens within a view (visible and masked), equal weights;
 $\big[\cos(g_k(r_i),g_k(r_j))-\cos(\mathrm{LN}(h_{k,m(i)}),\mathrm{LN}(h_{k,m(j)}))\big]^2$, mean over $k$;
 crop weights as alignment \\
Schedules & $\beta_g$: $1.0\to0.1$ linearly over the first 12.5k steps, then 0.1; $\beta_s$: $0\to0.05$ over the
 first 12.5k steps, then linearly to 1.0 at the last step \\
\midrule
\multicolumn{2}{@{}l}{\emph{Optimization and compute}} \\
Steps, batch & 125k $\times$ 1,024 samples (64 per GPU, 16 H200), each with two view sets \\
Optimizer & AdamW ($\beta=0.9,0.999$), gradient clipping at norm 3.0, bf16 autocast, loss reductions in fp32 \\
Learning rate & $3\times10^{-4}$ per 64 samples with square-root batch scaling (peak $1.2\times10^{-3}$); linear
 warm-up 25k steps; cosine decay to $10^{-6}$; layer-wise decay 0.9; patch embedding $\times0.2$ \\
Weight decay & $0.04\to0.4$ (cosine); none on biases, norms and LayerScale \\
Data pipeline & each node trains on a fixed quarter of the acquisitions, staged on local disk; a GPU batch of 64 holds
 $\approx64$ distinct acquisitions; each loaded acquisition serves 4 samples in different steps \\
Compute & 4 nodes $\times$ 4 H200 (distributed training); about 1,300 samples/s (median 1,313); 27.8\,h wall time in two job
 segments including data staging (445 GPU-hours) \\
\bottomrule
\end{tabular}
\end{table}

\paragraph{Calibration of the perturbations.}
The kernel bounds and the noise cap are fitted to data. The thickness range, the dose range, the offset and all
probabilities are design choices within the range of clinical acquisitions. The kernel bounds were fitted on 135
CT-RATE reconstruction pairs on identical grids, balanced over 26 kernel combinations, inside the body, for HU values
up to 1,500 and in three central slabs of 40 slices. Mapping the sharp member to the smooth member by a least-squares
fit of an in-plane Gaussian on a grid of 0 to 3\,mm needs a median $\sigma$ of 0.6\,mm (90th percentile 0.9\,mm).
Mapping the smooth member to the sharp member by an unsharp mask of 1\,mm width, fitted in closed form, needs a median
amount of 0.65 (90th percentile 1.79). The noise ratio of the sharp to the smooth member has a median of 2.3.
\ctjem{} uses the 90th percentiles as upper bounds ($\sigma\le0.9$\,mm, amount $\le1.8$). In 356 NLST pairs with 32
kernel combinations, the median and the 90th percentile were 0.6 and 0.8\,mm for $\sigma$ and 0.53 and 1.56 for the
amount, inside these bounds. Added noise follows the noise power spectrum of each scan, and the total noise is capped
at 69\,HU, the 99th percentile measured on real scans. The noise of every volume is estimated once on the canonical
grid. Up to 400 in-plane patches of $24\times24$\,mm that lie fully inside the body and have all voxels in
$[-300,300]$\,HU are detrended by a plane, and the quarter with the lowest residual standard deviation is kept. The
noise estimate is their median residual standard deviation, in soft tissue and with fat as fallback. The noise power
spectrum is their Hann-windowed radial power spectrum in 12 bins up to 0.5 cycles per mm, and the slice-to-slice
correlation is the median correlation with the neighboring slice.

\paragraph{Design choices and shared settings.}
Table~\ref{tab:jemdiff} lists the design choices of \ctjem{} with the CT property or observation behind each of them
and, for reference, the corresponding setting of JEM on natural images \citep{seitzer2026jem}. The remaining settings
are adopted from JEM, namely $K=4096$, $\tau=0.1$, the head architecture, four registers and no class token, the view
structure, the crop weights of 0.2 and 0.8, the depth weights of 0.25, 0.25 and 1, the schedules of $\beta_g$ and
$\beta_s$, and the optimizer recipe with its base learning-rate rule, weight decay, layer decay and EMA. The final
learning rate is $10^{-6}$, and where JEM leaves a setting open, the training recipe follows DINOv3
\citep{simeoni2025dinov3}. In its original form \citep{seitzer2026jem}, the global regularizer is
$\Rglob=-\sum_s w_s\big[H(\qbar_s)-\tfrac{1}{N_s}\sum_{i\in s}H(q_i)\big]$, and Eq.~\eqref{eq:rglob} follows from
$\sum_s w_s H(\qbar_s)=H(\qbar)-\sum_s w_s\KL(\qbar_s\Vert\qbar)$.
On natural images, this objective depends far more on the alignment of visible tokens than on masking. Removing the
masked-patch loss costs 1.5 points of ImageNet accuracy and 2.1 mIoU on ADE20k, removing masking altogether costs 2.8
mIoU, and removing the visible-token alignment costs 20 mIoU \citep{seitzer2026jem}. In \ctjem{}, the visible and the
masked loss are each a mean per view that is averaged over
the views with such tokens.

\begin{table}[!htbp]
\centering\footnotesize
\caption{\textbf{Design choices of \ctjem{} for CT}, with the CT property or observation behind each choice where one
applies, next to the corresponding setting of JEM on natural images \citep{seitzer2026jem}.}
\label{tab:jemdiff}
\setlength{\tabcolsep}{4pt}
\renewcommand{\arraystretch}{1.1}
\begin{tabular}{@{}>{\raggedright\arraybackslash}p{2.6cm}>{\raggedright\arraybackslash}p{4.6cm}>{\raggedright\arraybackslash}p{3.6cm}>{\raggedright\arraybackslash}p{3.6cm}@{}}
\toprule
 & \ctjem{} & Reason in CT & JEM (natural images) \\
\midrule
Backbone and tokens & ViT-B, 3D tokens of $16{\times}16{\times}15$\,mm & & ViT-L, 2D 16-pixel patches \\
Supervised depths; $\Rstruct$ layers & 4, 8, 12; 0, 4, 8 & & 8, 16, 24; 0, 8, 16 \\
Position & 3D axial RoPE, one mm scale for all views, no jitter & & 2D axial RoPE \\
Scale and orientation & one token grid at a fixed physical scale, no flips & size and side are diagnostic & random-resized crops rescaled to a pixel grid; shared horizontal flip \\
View differences & real reconstruction pairs; calibrated dose noise, kernel and slice thickness; HU offset $\le\pm5$\,HU & intensities are
 measurements (HU); the acquisition varies & independent photometric distortions (color jitter, grayscale, blur, solarization) \\
Tokens in the losses & body tokens only, in every term & much of a scan volume is air & all patches \\
Minimum student--teacher overlap & 30\% (global), 50\% (local) & & 10\% \\
Masking & 50\% of views; 45\,/\,30\% of body tokens & focal findings are not
 predictable from context & 80\% of views; 65\,/\,50\% of tokens \\
$w_{\text{vis}}/w_{\text{msk}}$ & 0.5 / 0.5 & with fewer tokens masked, keeps the weight of one masked token relative to one visible token & 0.2 / 0.8 \\
$\Rglob$ & $0.5{:}1.5{:}1.5$, the term weights that JEM reports for training without an EMA teacher; EMA-smoothed slot marginals from step 20k & the codebook collapses early in training with unit
 weights & unit weights $1{:}1{:}1$ (Eqs.~5--6 of \citep{seitzer2026jem}) \\
Drop path & 0.1 & & 0.3 \\
Schedule & 125k $\times$ 1,024; warm-up 25k; peak learning rate $1.2\times10^{-3}$ & & 500k $\times$ 2,048; warm-up 50k; peak learning rate
 $1.7\times10^{-3}$ \\
\bottomrule
\end{tabular}
\end{table}

\paragraph{Pretraining data.}
Table~\ref{tab:data} summarizes the three encoders, and Table~\ref{tab:data-full} gives their pretraining counts per
dataset. \ctjem{} draws a dataset with fixed weights (CT-RATE 0.20, NLST 0.20, Merlin 0.24, CancerVerse 0.24,
AbdomenAtlas 0.12) for balancing thoracic and abdominal CT coverage, and then an acquisition uniformly.

\begin{table}[!htbp]
\centering\footnotesize
\caption{\textbf{Compared encoders.} Objective, backbone, compute and pretraining datasets (\yes{}~used for pretraining). No encoder uses labels or reports. Counts refer to volumes for \ctjem{} and \tapjepa{} and to the reported study total
for VoxelFM. The \ctjem{} count excludes all held-out test scans. Atlas denotes AbdomenAtlas~3.0 mini and Other denotes 30 further public collections. VoxelFM also uses a KoLeo regularizer, and its GPU-hours are not reported. Per-dataset counts are in Table~\ref{tab:data-full}.}
\label{tab:data}
\setlength{\tabcolsep}{4pt}
\newcommand{\stk}[2]{\begin{tabular}[c]{@{}l@{}}#1\\#2\end{tabular}}
\newcommand{\rot}[1]{\rotatebox{90}{#1}}
\begin{tabular}{@{}lllr ccc ccc c@{}}
\toprule
 & & & & \multicolumn{3}{c}{Chest} & \multicolumn{3}{c}{Abdomen} & \\
\cmidrule(lr){5-7}\cmidrule(lr){8-10}
Encoder & Objective & Backbone; compute & Count & \rot{NLST} & \rot{CT-RATE} & \rot{INSPECT} & \rot{Merlin} & \rot{Atlas} & \rot{CancerVerse} & \rot{Other} \\
\midrule
\textbf{\ctjem{} (ours)} & JEM & \stk{ViT-B, 16\,mm tokens}{445 H200 GPU-h} & 142k & \yes & \yes & \no & \yes & \yes & \yes & \no \\[6pt]
\tapjepa{} & JEPA & \stk{ViT-B, 24\,mm tokens}{1,620 H200 GPU-h} & 114k & \yes & \yes & \no & \yes & \yes & \no & \no \\[6pt]
VoxelFM & DINO, iBOT & \stk{ViT (width 864), 14\,mm tokens}{100k it.\ $\times$ 2,048 on 8 L40S} & 137k & \yes & \yes & \yes & \yes & \no & \no & 30 sets \\
\bottomrule
\end{tabular}
\end{table}

\begin{table}[!htbp]
\centering\footnotesize
\caption{\textbf{Pretraining counts per dataset} as reported. \ctjem{} counts volumes after exclusion of all test
sets used here (120,637 scans), \tapjepa{} volumes and VoxelFM studies. The numbers of VoxelFM are those of
the data table of its paper, whose rows sum to 98,232, while its text states 137,107.}
\label{tab:data-full}
\setlength{\tabcolsep}{6pt}
\begin{tabular}{@{}llrrr@{}}
\toprule
Region & Dataset & \ctjem{} & \tapjepa{} & VoxelFM \\
\midrule
Chest & NLST (low dose) & 55,800 & 56,897 & 13,587 \\
 & CT-RATE & 45,212 & 37,126 & 25,692 \\
 & INSPECT & -- & -- & 23,203 \\
Abdomen & Merlin (abdomen--pelvis) & 15,308 & 12,255 & 15,331 \\
 & AbdomenAtlas 3.0 mini & 7,199 & 7,333 & -- \\
 & CancerVerse (oncology) & 18,807 & -- & -- \\
Other & 30 further collections & -- & -- & 20,419 \\
\midrule
 & Total & 142,326 & 113,611 & 98,232 (137,107 stated) \\
\bottomrule
\end{tabular}
\end{table}

\paragraph{Data preparation.}
Every volume is converted once to a canonical record with RAS (right, anterior, superior) orientation, linear resampling of the image to
$1\times1\times1.5$\,mm (nearest neighbor for masks) and int16 HU values clipped to $[-1024,3071]$. AbdomenAtlas,
CancerVerse and RAD-ChestCT are distributed clipped to $\pm1000$\,HU by their publishers, so their bone channel, which
spans 100 to 2,000\,HU, does not exceed 0.474 before the perturbations (seven CancerVerse volumes are not clipped).
This concerns 18\% of the pretraining volumes. The body mask is obtained from HU $>-500$ by a 3\,mm closing, a 6\,mm
erosion that disconnects the table, per-slice hole filling and selection of the largest connected component, and
records are cropped to the body bounding box plus 10\,mm. Quality control removed 14 CT-RATE, 2,129 NLST, 3 Merlin,
66 AbdomenAtlas and 713 CancerVerse volumes. The criteria were series that could not be assembled or read, a
$z$-extent below 100\,mm, fewer than 20 slices, a slice spacing above 5\,mm, an in-plane spacing above 2\,mm, a
matrix below 128, or implausible HU or foreground statistics. For NLST, one series per study is kept, with the soft
kernel first and then the thinnest slices. Near-duplicates are found among candidate pairs with matching body extent
and HU statistics by a normalized cross-correlation of at least 0.90 between $4\times4\times3$-voxel thumbnails (HU
clipped to $\pm1000$, overlap of at least 0.9) and are linked transitively. A duplicate cluster that touches an
evaluation hold-out leaves the pretraining pool (161 groups), and duplicates within the pool are sampled as one
acquisition, which gives the 118,772 acquisitions of the sampler. A reconstruction pair is verified by an integer
offset between the two grids and a normalized cross-correlation of at least 0.90 between the lung-window images,
smoothed with $\sigma=1.5$\,mm, inside both bodies over at least 50\% common $z$-extent and at least 8 common voxels
per axis. In CT-RATE, 21,494 acquisitions have a verified pair, and 41,480 verified NLST pairs link 31,096
pretraining series with alternate reconstructions. The alternates serve only as pair members and are not among the
142,326 volumes. The total of 74,286 includes 15,308 Merlin studies and 7,199 AbdomenAtlas cases,
as neither dataset provides patient identifiers.

\paragraph{Ablation runs.}
\label{app:ablation-runs}
The ablations of Sec.~\ref{sec:ablations} use the configuration of the reported model with the run shortened to
20,000 steps at a batch size of 1,024 on 16 H200 GPUs, about 4.3\,h each. The warm-up takes 2,000 steps to the same
peak learning rate ($1.2\times10^{-3}$), the cosine schedules of learning rate, weight decay and teacher momentum
span the 20,000 steps, $\beta_g$ falls from 1.0 to 0.1 over the first 12,500 steps, $\beta_s$ rises from 0.05 at step
12,500 to 1.0 at step 20,000, and the slot marginals are smoothed from step 1,600. The runs train on a fixed subset of 25,000 acquisitions (CT-RATE 6,250, NLST 6,250,
Merlin 5,000, CancerVerse 5,000 and AbdomenAtlas 2,500, in all 31,314 volumes plus NLST alternates as pair members)
with seed 0. All runs therefore share the initial weights and the data order, except where a run changes the
sampling of pairs, perturbations or masks, and the second run of the reference differs only in the seed. Each run is
evaluated at its EMA teacher of step 20,000 with the within-organ analysis on the test scans and with the monitoring
probes (App.~\ref{app:guards}).

\paragraph{Software and compute.}
Training and evaluation run in an Apptainer container with PyTorch 2.7.1 (CUDA 12.8) and FlashAttention 2.7.3 on
nodes with NVIDIA H200 GPUs. The reported model took 445 GPU-hours, and each ablation run took about 70
GPU-hours plus about 6 GPU-hours of probes. The eleven ablation runs with their probes, the evaluation of the three
encoders and technical test runs took a further 1,245 GPU-hours.

\FloatBarrier
\section{Training stability}
\label{app:stability}
\begin{figure}[!htbp]
  \centering
  \includegraphics[width=\linewidth]{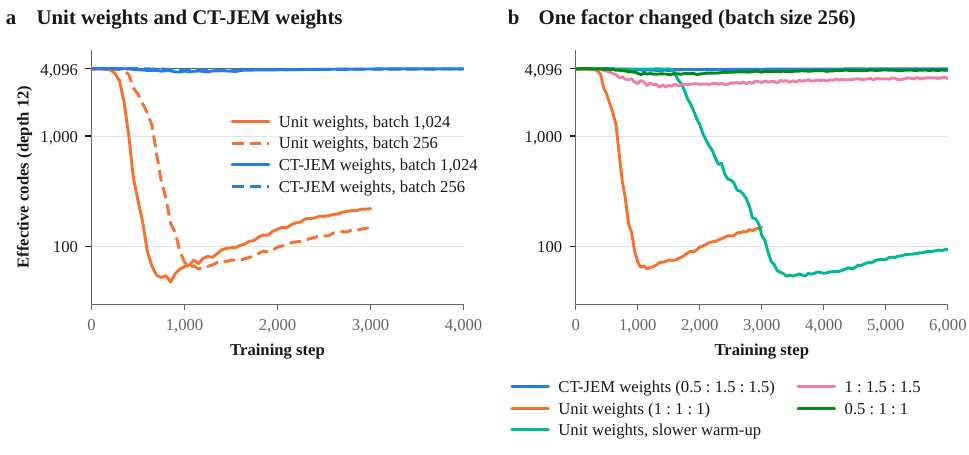}
  \caption{\textbf{Codebook collapse under unit term weights of $\Rglob$ on CT.} Effective codes of the depth-12
  head (batch statistics, log scale) of runs with identical core configuration, seed and data order. (a) Unit weights (1\,:\,1\,:\,1), the default of JEM \citep{seitzer2026jem}, and the weights of \ctjem{} (0.5\,:\,1.5\,:\,1.5) at batch sizes of 256 and 1,024. (b) Runs at a batch size of 256 that change one factor of the unit-weight setting, namely a 12.5 times slower learning-rate warm-up, weights of 1.5 for the spread and position terms (1\,:\,1.5\,:\,1.5), or a weight of 0.5 for the confidence term (0.5\,:\,1\,:\,1).  The gray line marks 4,096 codes.}
  \label{fig:stability}
\end{figure}

With unit weights for the three terms of Eq.~\eqref{eq:rglob}, the default of JEM \citep{seitzer2026jem}, the
codebook collapsed early in training on CT (Fig.~\ref{fig:stability}a). In a run at the training batch size of 1,024
that was otherwise identical to the reference run of the ablations, the number of effective codes at depth 12 fell
from 4,075 at step 50 to 1,021 at step 400 and 52 at step 750. It had recovered only to 220 at step 3,000, where the
run was stopped. The reference run with the weights of \ctjem{} kept 3,870 effective codes at step 750 and about
4,000 from step 2,000 on. At a batch size of 256, unit weights left 72 effective codes at step 1,000, and the weights
of \ctjem{} kept 3,900 to 4,060.

Three further runs at a batch size of 256 each changed one factor of the unit-weight setting
(Fig.~\ref{fig:stability}b). The schedule of the reported model, whose warm-up is 12.5 times slower, delayed the
collapse and did not prevent it (1,265 effective codes at step 2,000 and 57 at step 4,000). Lowering
only the confidence weight to 0.5 prevented the collapse (lowest value 3,603), and raising only the spread and
position weights to 1.5 prevented it partly (lowest value 2,763). With unit weights, the sharpening of the code
distributions thus outruns their spreading early in training. The same regime is reported for JEM trained without an
EMA teacher, which leaves it with a weight of 0.5 for the conditional-entropy part and 1.5 for the marginal-entropy
part of the regularizer and with a regularizer weight of 0.5 after its decay \citep[App.~A.3]{seitzer2026jem}.
\ctjem{} uses these term weights with its EMA teacher and keeps the regularizer schedule from 1.0 to 0.1. The weight
of 1.5 applies to the spread term and to the position term, because the per-position marginal entropy of the original
formulation contains both. Why the CT setting
reaches this regime with an EMA teacher was not examined. Table~\ref{tab:health} lists the codebook statistics and
the monitoring probes of the reported model during training.

\begin{table}[!htbp]
\centering\footnotesize
\caption{\textbf{Codebook and probe trajectory of the reported model.} The upper rows give batch statistics of the
head at depth 12, namely the effective codes $\exp H(\qbar)$ of the pooled usage, which include the EMA smoothing of
the slot marginals from step 20,000, and the mean token entropy $H(T\mid X,S)$ in nats. The lower rows give the
monitoring probes on held-out test data at the saved checkpoints (App.~\ref{app:guards}), namely organ Dice and
token-level lesion AP from the frozen final tokens, CT-RATE macro AUROC and the cosine between the backbone tokens of
two real reconstructions of held-out scans.}
\label{tab:health}
\setlength{\tabcolsep}{4.5pt}
\begin{tabular}{@{}lcccccc@{}}
\toprule
Step & 5k & 30k & 50k & 80k & 100k & 125k \\
\midrule
Effective codes (of 4,096)\up & 3,819 & 3,859 & 3,974 & 4,021 & 4,027 & 4,032 \\
Mean token entropy & 3.27 & 1.45 & 1.26 & 1.13 & 1.07 & 1.02 \\
\midrule
Step & 20k & 40k & 60k & 80k & 100k & 125k \\
\midrule
Organ Dice (AbdomenAtlas)\up & 0.420 & 0.505 & 0.509 & 0.511 & 0.509 & 0.511 \\
Lesion AP CancerVerse\up & 0.449 & 0.545 & 0.568 & 0.569 & 0.563 & 0.561 \\
Lesion AP AbdomenAtlas\up & 0.146 & 0.359 & 0.385 & 0.406 & 0.415 & 0.382 \\
CT-RATE AUROC (monitoring probe)\up & 0.780 & 0.809 & 0.807 & 0.799 & 0.797 & 0.798 \\
Token cosine across reconstructions\up & 0.959 & 0.986 & 0.987 & 0.987 & 0.989 & 0.990 \\
\bottomrule
\end{tabular}
\end{table}

\FloatBarrier
\section{Evaluation protocols}
\label{app:protocols}

\paragraph{Hold-outs.}
All test scans are excluded from the pretraining pool, and a script checks the exclusion. For CT-RATE, the hold-out
consists of the official validation set (3,002 volumes of 1,564 acquisitions) and of the training-split patients of
the ReXGroundingCT test set (107 patients) and of its hidden test sets (281 patients). The ReXGroundingCT test set
used here has 451 scans, 414 from the CT-RATE validation set and 37 from CT-RATE training-split patients. For Merlin,
the official validation (5,053) and test (5,125) studies are held out. For AbdomenAtlas, the hold-out is the test
set that its publishers name IID (916 cases) and an internal extension (923 cases), which provides the validation scans of the dense probes. For
CancerVerse, a validation split (2,475 volumes) and a test split (2,425 volumes) with 2,881 patients in both were
drawn with shares of 10\% each, by conservative split groups that are merged over content links and stratified by the
rarest lesion organ. For NLST, the Sybil development and test sets, the Sybil and NLSTSeg annotation sets and the
LongCT cohort are held out (5,353 patients, 14,873 scans). Near-duplicates of hold-out scans were removed from the
pool (161 groups, of which 158 in AbdomenAtlas, one in CT-RATE and two in NLST). Splits are by patient, except for
Merlin (by study) and AbdomenAtlas (by case). Probe training scans may come from the pretraining pool, for all
encoders.

\paragraph{Scan level.}
Token features are the final tokens or the residual stream after block 8 or 4 before the final LayerNorm,
standardized per channel with the mean and standard deviation of the training split of the probe. For \ctjem{}, the
whole record is tiled into windows of $8^3$ tokens at a stride of four tokens with window-local RoPE coordinates, a
token feature is the mean over the windows that contain the token, and only tokens that touch the body are kept. The
probe candidates are mean, max, mean-attention, learned-attention and multi-query attention pooling with 12 queries,
each at learning rates of 0.003, 0.01, 0.03 and 0.1. They are trained with SGD (momentum 0.95, batch size 16, no
weight decay, cosine schedule to 0, 12,500 steps, masked binary cross-entropy, seed 42). Diverging candidates are
dropped, and the candidate with the best validation macro AUPRC is evaluated once on the test set
\citep{drexel2026tapjepa,colipri2025}. The selected probe was learned-attention pooling for \ctjem{} and VoxelFM and multi-query attention pooling for
\tapjepa{} on CT-RATE, and multi-query attention pooling for \ctjem{} and \tapjepa{} and learned-attention pooling
for VoxelFM on Merlin-30, all at a learning rate of 0.1. The tokens after blocks 8 and 4 of \ctjem{} selected
learned-attention pooling at the same learning rate, except for block 4 on CT-RATE (multi-query attention pooling). For CT-RATE, probe training and validation use 44,163 and 2,217 volumes, a
patient-disjoint split of the official training set, and the test set has 3,002 volumes, so every reconstruction of
the 1,564 test acquisitions is scored. Merlin-30 uses 15,174, 5,016 and 5,082 studies for training, validation and
test with the 30 findings of the publisher, and uncertain labels are masked. RAD-ChestCT comprises 3,630 scans from
the publisher's volumes of 0.8\,mm, resampled to the canonical grid. The selected CT-RATE probe of each encoder and
its CT-RATE channel statistics are applied unchanged, and 16 of the 18 CT-RATE findings are scored with the label
mapping of \citet{buess2026alo} (Table~\ref{tab:radmap}).

\begin{table}[!htbp]
\centering\footnotesize
\caption{\textbf{Mapping of the CT-RATE findings to RAD-ChestCT labels} \citep{buess2026alo}. A RAD-ChestCT target is positive if any of the listed abnormalities is present at any location. Mosaic attenuation pattern has no counterpart, and coronary artery wall calcification maps to the same labels as arterial wall calcification and is left out as a duplicate, so 16 of the 18 findings are scored.}
\label{tab:radmap}
\setlength{\tabcolsep}{5pt}
\begin{tabular}{@{}lp{10.6cm}@{}}
\toprule
CT-RATE finding & RAD-ChestCT label or labels \\
\midrule
Medical material & \texttt{pacemaker\_or\_defib}, \texttt{catheter\_or\_port}, \texttt{hardware}, \texttt{stent}, \texttt{suture}, \texttt{staple}, \texttt{chest\_tube}, \texttt{tracheal\_tube}, \texttt{gi\_tube}, \texttt{breast\_implant}, \texttt{heart\_valve\_replacement}, \texttt{clip} \\
Arterial wall calcification & \texttt{calcification}, \texttt{scattered\_calc} \\
Cardiomegaly & \texttt{cardiomegaly} \\
Pericardial effusion & \texttt{pericardial\_effusion} \\
Hiatal hernia & \texttt{hernia} \\
Lymphadenopathy & \texttt{lymphadenopathy} \\
Emphysema & \texttt{emphysema} \\
Atelectasis & \texttt{atelectasis} \\
Lung nodule & \texttt{nodule}, \texttt{nodulegr1cm}, \texttt{scattered\_nod} \\
Lung opacity & \texttt{opacity} \\
Pulmonary fibrotic sequela & \texttt{fibrosis} \\
Pleural effusion & \texttt{pleural\_effusion} \\
Peribronchial thickening & \texttt{bronchial\_wall\_thickening} \\
Consolidation & \texttt{consolidation} \\
Bronchiectasis & \texttt{bronchiectasis} \\
Interlobular septal thickening & \texttt{septal\_thickening} \\
\bottomrule
\end{tabular}
\end{table}

\paragraph{Input preparation of the compared encoders.}
VoxelFM is used with its public checkpoint, a ViT with 12 blocks and a width of 864. For the scan-level benchmarks it
reads the original image files through its own loader. For the dense probes and the feature-level consistency
analysis it reads the canonical record through its own preprocessing, and its normalized patch tokens are used. This
preprocessing clips HU values to $[-1000,1900]$, crops the foreground, resamples anisotropic inputs isotropically to
the finest spacing but not below 0.75\,mm (1.0\,mm for the canonical records), normalizes with its training
statistics and uses at most 25,000 patches, so very large volumes get tokens slightly coarser than 14\,mm.
App.~\ref{app:native} shows that its native input gives the same conclusions. \tapjepa{} is used with its benchmark
checkpoint, the student encoder at step 49,200. It reads patches of $16\times24\times24$ voxels (24\,mm) on the same
canonical grid in three windows (lung $[-1350,150]$, soft tissue $[-160,240]$ and bone $[-500,1300]$\,HU) within a
center crop of 480\,mm and encodes only body-occupied tokens as one sequence with RoPE relative to the body bounding
box. 

\paragraph{Dense probes.}
Each encoder runs on its own token grid, and every canonical voxel is mapped to a continuous token coordinate per
axis. For \ctjem{} the mapping is the patch partition, for VoxelFM the exact chain of foreground crop, two resizings,
patch crop and $14^3$ patches, and for \tapjepa{} its center crop of 480\,mm with 24\,mm patches. For \tapjepa{},
voxels outside this field of view and tokens outside the body are predicted as background. This concerns 0.8\% of the
lesion volume and 2.1\% of the organ volume of the AbdomenAtlas test scans, 1.3\% and 1.3\% for CancerVerse and 0.4\%
of the finding volume for ReXGroundingCT, too little to change any comparison.
Soft token targets are the class fractions of the voxels of a token. The probe, a batch normalization and a linear
map with softmax over classes and background, is trained on body tokens (all lesion tokens and up to 4,000 others per
scan) with AdamW for 3,000 steps in batches of 16,384 tokens with 5\% warm-up and linear decay. Learning rates of
$10^{-4}$, $3\times10^{-4}$ and $10^{-3}$ are combined with weight decays of $10^{-3}$ and $10^{-2}$, and the probe
is selected on validation soft Dice. Logits are interpolated trilinearly in token coordinates to every voxel. Organ
Dice uses the argmax and averages over the 16 organs, skipping organs absent from the reference. Lesions are scored
by $s=1-p(\text{background})$ inside the body. Voxel-level AP is computed from per-scan histograms, and lesion Dice
at a threshold chosen on 100 validation scans from $\{0.05,0.10,\dots,0.95,0.97,0.99\}$. For lesion-wise detection,
reference lesions are 26-connected components, a lesion is detected if the maximum score inside it reaches the
threshold, and false positives are predicted components inside the body that touch no reference lesion. Detection
sensitivity is the mean over matched numbers of 0.5 to 8 false-positive components per scan, interpolated on a grid
of 25 thresholds. The cohorts are AbdomenAtlas (400 pretraining scans for fitting, 200 scans of the internal
extension for validation and 916 test scans, with 16 organs and tumors of liver, kidney, pancreas and colon),
CancerVerse (600, 200 and 800 lesion-positive scans, 13 lesion types) and ReXGroundingCT (390 and 109 of its 499
development scans for fitting and validation, split by patient, and 451 test scans).
AbdomenAtlas~3.0 provides radiologist-revised masks for liver, kidney and pancreatic
lesions. Colon lesion masks are available only for the Medical Segmentation Decathlon
(MSD) colon cancer subset \citep{antonelli2022msd,simpson2019msd} (182 cases, 20 in our
test set). The dataset release notes do not describe how the colon masks were
generated or reviewed.

\paragraph{Finding families and annotations of ReXGroundingCT.}
The nine finding families are the categories 1a to 1e and 2a to 2d of the dataset \citep{rexgroundingct2025}. This
selection was fixed before the reported model was trained. It leaves out pleural effusion or thickening (2e) and
pneumothorax (2g, four test scans), which are findings of the pleural space, honeycombing (2f, three test scans) and
the two residual categories named ``other'' (1f, 2h).
The masks of the test split of ReXGroundingCT are withheld, so the 451 test scans used here are held-out scans with
public masks, 447 from its training split and four from its validation split. In the training split, annotators
segmented no more than three representative instances per finding \citep{rexgroundingct2025}. Of the 1,208 findings
of the nine families in the 451 scans, 353 (in 241 scans) have three or more segmented instances and may therefore
be incomplete, as have 353 of 1,114 in the 499 development scans. Unsegmented instances count as false positives in
the detection analysis and as negative tokens in the within-organ analysis. This lowers the absolute values and
applies to every encoder and every ablation run alike.

\paragraph{Example scans and refits of the probes.}
The two scans of Fig.~\ref{fig:qual}a were selected by a fixed rule. Eligible are the AbdomenAtlas test scans outside
the pretraining set of \tapjepa{} and fully inside its field of view that have a lesion of the given type of at
least 20\,mm (16 scans with a kidney lesion, 15 with a liver or pancreatic lesion). For each of the two cases, the
eligible scan whose mean per-scan lesion AP over the three encoders is closest to the 75th percentile of the
eligible scans was taken. Each lesion region is shown at the validation-selected threshold of its encoder. The
AbdomenAtlas probes were refitted twice for this figure. Organ Dice was reproduced within 0.002 and the within-organ
AUROC exactly, and lesion AP changed by up to 0.045 between fits. The first fit and the two refits gave 0.535, 0.550
and 0.564 for \ctjem{}, 0.383, 0.390 and 0.345 for \tapjepa{} and 0.202, 0.235 and 0.237 for VoxelFM. The tables
report the first fit, Fig.~\ref{fig:qual}a shows the second refit, and every comparison holds for each fit. The
spread comes from the fit of the probe, which is not deterministic on the GPU with identical settings and seeds.

\paragraph{Within-organ discrimination.}
For each lesion type or finding family, we restrict sampling to scans positive for that
target. Positive tokens in the parent organ contain at least one voxel annotated for the
target. The remaining tokens of that organ in those scans serve as negatives. A token belongs to the organ if its plurality label is that organ (AbdomenAtlas
and CancerVerse, where the kidney label of CancerVerse includes cysts) or, for ReXGroundingCT, if it contains lung
voxels. An L2-regularized logistic regression ($C=1$, class-balanced) on features standardized within each training
fold is evaluated out of fold over five folds, which are assigned by a hash of the patient or study group and are
identical for all encoders. AUROC is computed over the pooled out-of-fold scores. The cohorts are the 742
lesion-positive scans among the 1,839 held-out AbdomenAtlas scans of the IID test set and the internal extension, of
which 736 enter at least one lesion type, the 982 lesion-positive CancerVerse test scans, and the 451 ReXGroundingCT
test scans. For CancerVerse, the six most frequent lesion types are analyzed (59 to 637 scans per type, compared
with at most 37 for any other type), a list that was fixed before the reported model was trained.
The classifier receives the token feature only. App.~\ref{app:dense-extra} reports the tokens per encoder and a
classifier on the token position alone. For CancerVerse colon lesions, 53 of the 59 scans had at least one positive token on the
\tapjepa{} grid. The remaining six scans had no positive token and were excluded from this
\tapjepa{} analysis.

\paragraph{Consistency across reconstructions.}
At scan level, every CT-RATE test acquisition with at least two reconstructions contributes its first two (1,432
pairs of 1,192 patients). All but two pairs differ in kernel, and 968 also differ in voxel spacing. The CT-RATE probe
of each encoder scores both members. Rank shift is the mean absolute difference between the percentile ranks of the
two members among all test volumes, averaged over findings. Flips are binary probe outputs that differ at a threshold
matched to the prevalence, the $(1-\text{prevalence})$ quantile of the test scores. At feature level, 200 verified
hold-out pairs are used, one per patient, 139 from the CT-RATE validation set and 61 from training-split patients
held out for ReXGroundingCT, which VoxelFM may have seen. Member B is placed on the grid of member A by the
registered integer offset. Up to 800 points of a lattice of $16\times24\times24$ voxels inside the common body are
sampled (at least 50, one per token), and the feature of a point is that of the token containing it. Retrieval is
the share of points whose nearest neighbor by cosine similarity among all points of the other reconstruction is the
same point, and CKA is linear CKA between the two matrices of point features.

\paragraph{Monitoring probes.}
\label{app:guards}
Fixed, lighter probes run on every saved checkpoint. They give the probe columns of Table~\ref{tab:ablations} and the
probe rows of Table~\ref{tab:health}, and their values are not directly comparable with Tables~\ref{tab:token}
and~\ref{tab:scan}. Organ segmentation is probed on AbdomenAtlas with 400 pretraining scans for fitting, 200 scans of
the internal extension for selection and the 916 IID test scans, and is reported as mean organ Dice. Lesions are
scored by token-level AP. A body token is positive if at least 10\% of its voxels are lesion and is scored by
$1-p(\text{background})$, on AbdomenAtlas with the same scans and on CancerVerse with 600, 200 and 800
lesion-positive scans. For CT-RATE, a one-query attention probe (AdamW, learning rates of $10^{-4}$,
$3\times10^{-4}$ and $10^{-3}$ combined with weight decays of $10^{-3}$ and $5\times10^{-2}$, 2,000 steps) is fitted
on 2,000 pretraining scans and tested on the first reconstruction of the 1,564 acquisitions of the official
validation set, with the macro AUROC over 18 findings as result. Code agreement is the share of common body tokens
with the same top-1 code at depth 12 in 300 verified hold-out pairs of CT-RATE, reported together with the cosine
between their backbone tokens.

\paragraph{Code analyses.}
For the properties in the codes (Fig.~\ref{fig:codes}a, Table~\ref{tab:code-meta}), unperturbed pretraining scans
whose field of view contains the lung base, the reference of the body position, are stratified per dataset on the
label with 120 scans per class where available and grouped by identifier into five folds. Labels come from the metadata
of the publishers (kernel, slice thickness, vendor, tube voltage, contrast phase, sex, age) and from the measured
noise of each scan in tertiles. Kernels are grouped into soft and sharp by the kernel names of the vendor. Tokens are
balanced per class within 66 cells of body location, formed by cranio-caudal bins of 60\,mm relative to the lung
base, lateral thirds and front and back halves. Body position itself has the 11 cranio-caudal bins as classes and is
not balanced. The code readout is a class-balanced table of the label distribution per top-1 code, applied out of
fold, and chance-corrected balanced accuracy is $(\mathrm{BA}-1/C)/(1-1/C)$ for $C$ classes. Anatomical structure and
the analysis from backbone to codes (Table~\ref{tab:ladder}) use the development scans of ReXGroundingCT (499) and
AbdomenAtlas (1,145), which are pretraining scans. Pathology tokens (Fig.~\ref{fig:codes}c) are tokens at least half
filled by an annotated lesion of AbdomenAtlas or finding of ReXGroundingCT on the same development scans, healthy
tokens are tokens of the same tissue without any annotated voxel, and tokens with a smaller annotated share are left
out. The pathology share of a code is estimated on the other folds. A code with at least 30 tokens is
pathology-dominated with a pathology share of at least 0.5 and otherwise pathology-enriched with at least ten times
the base rate. The base rate is the share of pathology tokens among the pathology and healthy tokens of the cohort, which comprises all abdominal organs
for AbdomenAtlas and the lung for ReXGroundingCT. All other codes count as shared.

\paragraph{Statistics.}
Confidence intervals and paired differences are percentile bootstraps over patients, over patient groups for
CancerVerse, which also join records that share an accession, an image or a report, over studies for Merlin and over
cases for AbdomenAtlas. The scan-level, dense (Dice, AP, detection) and consistency metrics use 1,000 replicates, the
within-organ CIs 400 and their paired differences 200. In Table~\ref{tab:ablations}, the within-organ columns use 200
replicates over patients (lung) or cases (abdomen), and the probe columns 2,000 over scans, CT-RATE volumes or
reconstruction pairs. Merlin and AbdomenAtlas are released without patient identifiers. By source identifiers and
image matching, the 916 AbdomenAtlas test cases come from at least 896 patients, and the number of patients behind
the 5,082 Merlin test studies is not known. A difference is marked as significant when the paired CI excludes 0,
without correction for multiple comparisons.

\FloatBarrier
\section{Additional results}
\label{app:tables}
\let\origtable\table \let\endorigtable\endtable
\renewenvironment{table}[1][]{\origtable[H]}{\endorigtable}
\let\origfigure\figure \let\endorigfigure\endfigure
\renewenvironment{figure}[1][]{\origfigure[H]}{\endorigfigure}

\subsection{Token level}
\label{app:dense-extra}
Table~\ref{tab:froc-size} gives the detection sensitivity by lesion size. In the abdomen, the detection sensitivity
of \ctjem{} was higher than that of VoxelFM in every size bin and higher than that of \tapjepa{} from 10\,mm on
AbdomenAtlas and from 20\,mm on CancerVerse, with no significant difference in the smaller bins. In the lung,
\ctjem{} detected more findings than VoxelFM from 20\,mm, the two were equal below, and \tapjepa{} was ahead of both
for findings of 10 to 40\,mm.

\begin{table}[!htbp]
\centering\footnotesize
\caption{\textbf{Lesion detection by size.} Mean sensitivity over 0.5 to 8 false-positive components per scan, by
the diameter of the sphere with the volume of the lesion. \sig{}~The paired 95\% CI of the difference to \ctjem{}
excludes 0.}
\label{tab:froc-size}
\setlength{\tabcolsep}{4pt}
\begin{tabular}{@{}llccccc@{}}
\toprule
 & & \multicolumn{5}{c}{Mean sensitivity\up} \\
\cmidrule(lr){3-7}
Cohort & Encoder & all & $<10$\,mm & 10--20\,mm & 20--40\,mm & $\ge40$\,mm \\
\midrule
AbdomenAtlas & VoxelFM & 0.126\sig & 0.01\sig & 0.09\sig & 0.27\sig & 0.59\sig \\
 & \tapjepa{} & 0.160\sig & 0.02 & 0.08\sig & 0.35\sig & 0.79\sig \\
 & \ctjem{} & 0.244 & 0.04 & 0.17 & 0.62 & 0.87 \\
\midrule
CancerVerse & VoxelFM & 0.141\sig & 0.10\sig & 0.12\sig & 0.31\sig & 0.59\sig \\
 & \tapjepa{} & 0.312 & 0.30 & 0.19 & 0.45\sig & 0.77\sig \\
 & \ctjem{} & 0.309 & 0.27 & 0.21 & 0.56 & 0.86 \\
\midrule
ReXGroundingCT & VoxelFM & 0.172\sig & 0.01 & 0.08 & 0.23\sig & 0.42\sig \\
 & \tapjepa{} & 0.245\sig & 0.01 & 0.13\sig & 0.35\sig & 0.55 \\
 & \ctjem{} & 0.208 & 0.01 & 0.08 & 0.29 & 0.53 \\
\bottomrule
\end{tabular}
\end{table}

Table~\ref{tab:e2t-full} gives the within-organ discrimination per lesion type and finding family. \tapjepa{} was
below \ctjem{} for every lesion type and finding family, with a significant difference for three of three
AbdomenAtlas, four of six CancerVerse and seven of nine ReXGroundingCT types.

\begin{table}[!htbp]
\centering\footnotesize
\caption{\textbf{Within-organ discrimination per lesion type and finding family.} Test AUROC for CancerVerse and
ReXGroundingCT, whose finding families are its categories 1a to 1e and 2a to 2d \citep{rexgroundingct2025}. The
AbdomenAtlas values are in Table~\ref{tab:token}. \sig{}~The paired bootstrap 95\% CI of the difference to
the final tokens of \ctjem{} excludes 0. $^{\dagger}$VoxelFM with native input. Block 8 denotes the tokens of
\ctjem{} after block 8.}
\label{tab:e2t-full}
\setlength{\tabcolsep}{3.5pt}
\begin{tabular}{@{}llccccc@{}}
\toprule
 & & \multicolumn{5}{c}{AUROC\up} \\
\cmidrule(lr){3-7}
Cohort & Lesion type / finding & VoxelFM & native$^{\dagger}$ & \tapjepa{} & \ctjem{} & block 8 \\
\midrule
CancerVerse & adrenal gland & 0.705 & 0.683\sig & 0.704 & 0.763 & 0.767 \\
 & colon & 0.722\sig & 0.713\sig & 0.647\sig & 0.784 & 0.785 \\
 & kidney & 0.797\sig & 0.796\sig & 0.767\sig & 0.847 & 0.842 \\
 & liver & 0.865 & 0.858\sig & 0.824\sig & 0.871 & 0.894\sig \\
 & pancreas & 0.676 & 0.619\sig & 0.674 & 0.709 & 0.734\sig \\
 & stomach & 0.687\sig & 0.730 & 0.686\sig & 0.752 & 0.764 \\
\midrule
ReXGroundingCT & bronchial wall thickening & 0.862 & 0.856 & 0.803\sig & 0.852 & 0.852 \\
 & bronchiectasis & 0.780 & 0.739\sig & 0.764\sig & 0.811 & 0.819\sig \\
 & emphysema & 0.644\sig & 0.552 & 0.549 & 0.581 & 0.592 \\
 & septal thickening & 0.629 & 0.568 & 0.584 & 0.615 & 0.651\sig \\
 & micronodules & 0.693 & 0.737 & 0.697\sig & 0.770 & 0.755\sig \\
 & linear opacity & 0.835 & 0.822 & 0.784\sig & 0.823 & 0.834\sig \\
 & atelectasis / consolidation & 0.879\sig & 0.884\sig & 0.835\sig & 0.852 & 0.864\sig \\
 & ground glass & 0.860\sig & 0.868\sig & 0.810\sig & 0.822 & 0.834\sig \\
 & nodules or masses & 0.753 & 0.765 & 0.724\sig & 0.767 & 0.770 \\
\bottomrule
\end{tabular}
\end{table}

Table~\ref{tab:e2t-tokens} gives the positive and negative tokens of each encoder in the within-organ analysis. A
positive token of \ctjem{} is on average 22\% to 35\% filled by the lesion or finding, and about a third of the
positive tokens are filled by less than 5\%. The larger tokens of \tapjepa{} are filled less.
Table~\ref{tab:position} shows what the position of a token alone achieves under the same protocol. In the three
AbdomenAtlas organs it stays close to chance (at most 0.56). In the lung, the quadratic variant, which can express
central against peripheral location, reaches 0.81 for bronchial wall thickening and 0.73 for bronchiectasis, and all
variants reach 0.70 to 0.72 for micronodules. Colon lesions of CancerVerse reach 0.73 to 0.77. For these types, a
part of the within-organ AUROC of an encoder can come from the location that its tokens encode.

\begin{table}[!htbp]
\centering\footnotesize
\caption{\textbf{Tokens of the within-organ analysis per encoder.} Positive tokens contain at least one lesion or finding voxel on the token grid of the encoder (\ctjem{} $16\times16\times15$\,mm, VoxelFM 14\,mm, \tapjepa{} 24\,mm), negative tokens are the other tokens of the parent organ. Fill is the mean share of a positive token that the lesion or finding occupies, exact for \ctjem{} and estimated from four stored bins for the other encoders ($\approx$). Tokens are summed over the types or families of a cohort.}
\label{tab:e2t-tokens}
\setlength{\tabcolsep}{5pt}
\begin{tabular}{@{}llrrcc@{}}
\toprule
Cohort & Encoder & Positive & Negative & Fill & Share with fill $<0.05$ \\
\midrule
AbdomenAtlas, kidney & \ctjem{} & 14,100 & 83,556 & 0.35 & 0.31 \\
 & VoxelFM & 16,575 & 99,999 & $\approx$0.39 & 0.26 \\
 & \tapjepa{} & 5,821 & 27,536 & $\approx$0.24 & 0.43 \\
\midrule
AbdomenAtlas, liver & \ctjem{} & 16,379 & 153,626 & 0.33 & 0.32 \\
 & VoxelFM & 20,022 & 191,804 & $\approx$0.36 & 0.29 \\
 & \tapjepa{} & 6,812 & 45,298 & $\approx$0.22 & 0.46 \\
\midrule
AbdomenAtlas, pancreas & \ctjem{} & 2,057 & 8,818 & 0.22 & 0.35 \\
 & VoxelFM & 2,522 & 11,377 & $\approx$0.24 & 0.34 \\
 & \tapjepa{} & 876 & 2,353 & $\approx$0.14 & 0.46 \\
\midrule
CancerVerse, six types & \ctjem{} & 80,773 & 448,127 & 0.33 & 0.33 \\
 & VoxelFM & 95,593 & 572,340 & $\approx$0.35 & 0.30 \\
 & \tapjepa{} & 35,156 & 141,110 & $\approx$0.22 & 0.47 \\
\midrule
ReXGroundingCT, nine families & \ctjem{} & 54,018 & 1,577,758 & 0.29 & 0.32 \\
 & VoxelFM & 67,438 & 2,100,778 & $\approx$0.32 & 0.28 \\
 & \tapjepa{} & 24,496 & 533,875 & $\approx$0.18 & 0.47 \\
\bottomrule
\end{tabular}
\end{table}

\begin{table}[!htbp]
\centering\footnotesize
\caption{\textbf{Within-organ discrimination from the position of a token alone.} Same tokens (grid of \ctjem{}), labels, folds and classifier as in Table~\ref{tab:e2t-full}, with the token feature replaced by the token position. Absolute uses the token center in mm, relative the token center relative to the bounding box of the parent organ (both lungs for ReXGroundingCT), and quadratic the relative position with its squares and pairwise products. The column Tokens repeats the AUROC of the token features of \ctjem{}.}
\label{tab:position}
\setlength{\tabcolsep}{5pt}
\begin{tabular}{@{}llcccc@{}}
\toprule
 & & & \multicolumn{3}{c}{Position only (AUROC\up)} \\
\cmidrule(lr){4-6}
Cohort & Lesion type / finding & Tokens & absolute & relative & quadratic \\
\midrule
AbdomenAtlas & kidney & 0.895 & 0.558 & 0.517 & 0.536 \\
 & liver & 0.880 & 0.534 & 0.494 & 0.563 \\
 & pancreas & 0.768 & 0.537 & 0.553 & 0.552 \\
\midrule
CancerVerse & adrenal gland & 0.763 & 0.619 & 0.602 & 0.670 \\
 & colon & 0.784 & 0.731 & 0.770 & 0.749 \\
 & kidney & 0.847 & 0.558 & 0.559 & 0.536 \\
 & liver & 0.871 & 0.538 & 0.505 & 0.582 \\
 & pancreas & 0.709 & 0.529 & 0.552 & 0.562 \\
 & stomach & 0.752 & 0.567 & 0.558 & 0.561 \\
\midrule
ReXGroundingCT & bronchial wall thickening & 0.852 & 0.456 & 0.490 & 0.809 \\
 & bronchiectasis & 0.811 & 0.512 & 0.525 & 0.727 \\
 & emphysema & 0.581 & 0.583 & 0.586 & 0.553 \\
 & septal thickening & 0.615 & 0.512 & 0.459 & 0.491 \\
 & micronodules & 0.770 & 0.723 & 0.705 & 0.710 \\
 & linear opacity & 0.823 & 0.539 & 0.550 & 0.656 \\
 & atelectasis / consolidation & 0.852 & 0.628 & 0.609 & 0.633 \\
 & ground glass & 0.822 & 0.608 & 0.620 & 0.651 \\
 & nodules or masses & 0.767 & 0.514 & 0.489 & 0.527 \\
\bottomrule
\end{tabular}
\end{table}

\subsection{Scan level and consistency across reconstructions}
\label{app:scan-extra}
Tables~\ref{tab:ctrate-labels} and~\ref{tab:merlin-labels} give the scan-level results per finding.
Table~\ref{tab:robust} gives all measures of the consistency analysis of Sec.~\ref{sec:robust}, of which
Table~\ref{tab:scan} shows the rank shift and the share of flipped outputs.

\begin{table}[!htbp]
\centering\footnotesize
\caption{\textbf{Chest findings per label.} Test AUPRC of the scan-level probes on final tokens, with the CT-RATE
prevalence in parentheses. For RAD-ChestCT, the CT-RATE probe is applied unchanged to the 16 mapped findings.
\sig{}~The paired patient-bootstrap 95\% CI of the difference to \ctjem{} excludes 0.}
\label{tab:ctrate-labels}
\setlength{\tabcolsep}{4pt}
\begin{tabular}{@{}lcccccc@{}}
\toprule
 & \multicolumn{3}{c}{CT-RATE (AUPRC\up)} & \multicolumn{3}{c}{RAD-ChestCT (AUPRC\up)} \\
\cmidrule(lr){2-4}\cmidrule(lr){5-7}
Finding (prevalence) & \tapjepa{} & VoxelFM & \ctjem{} & \tapjepa{} & VoxelFM & \ctjem{} \\
\midrule
Medical material (0.102) & 0.626 & 0.667 & 0.647 & 0.656 & 0.681 & 0.664 \\
Arterial wall calcification (0.284) & 0.832 & 0.855 & 0.841 & 0.891 & 0.888 & 0.895 \\
Cardiomegaly (0.105) & 0.693\sig & 0.656\sig & 0.732 & 0.590 & 0.503\sig & 0.593 \\
Pericardial effusion (0.072) & 0.607\sig & 0.483\sig & 0.687 & 0.499\sig & 0.312\sig & 0.589 \\
Coronary artery wall calcification (0.252) & 0.751\sig & 0.798 & 0.793 & -- & -- & -- \\
Hiatal hernia (0.139) & 0.402\sig & 0.296\sig & 0.531 & 0.328\sig & 0.195\sig & 0.492 \\
Lymphadenopathy (0.257) & 0.578 & 0.540 & 0.553 & 0.292\sig & 0.321 & 0.353 \\
Emphysema (0.197) & 0.581 & 0.660\sig & 0.562 & 0.752\sig & 0.810\sig & 0.715 \\
Atelectasis (0.235) & 0.549\sig & 0.590 & 0.591 & 0.510 & 0.511 & 0.533 \\
Lung nodule (0.450) & 0.627\sig & 0.720\sig & 0.655 & 0.880\sig & 0.917\sig & 0.891 \\
Lung opacity (0.392) & 0.817\sig & 0.845 & 0.833 & 0.703 & 0.682\sig & 0.714 \\
Pulmonary fibrotic sequela (0.274) & 0.510 & 0.551 & 0.540 & 0.127\sig & 0.109\sig & 0.142 \\
Pleural effusion (0.123) & 0.894 & 0.877 & 0.890 & 0.881 & 0.858\sig & 0.881 \\
Mosaic attenuation pattern (0.082) & 0.503 & 0.534 & 0.507 & -- & -- & -- \\
Peribronchial thickening (0.116) & 0.428 & 0.481 & 0.425 & 0.146 & 0.166 & 0.159 \\
Consolidation (0.193) & 0.657\sig & 0.708 & 0.719 & 0.433 & 0.429 & 0.445 \\
Bronchiectasis (0.109) & 0.424 & 0.504\sig & 0.436 & 0.286\sig & 0.482\sig & 0.311 \\
Interlobular septal thickening (0.082) & 0.390 & 0.448\sig & 0.379 & 0.281 & 0.281 & 0.274 \\
\bottomrule
\end{tabular}
\end{table}
\begin{table}[!htbp]
\centering\footnotesize
\caption{\textbf{Abdominal findings per label.} Merlin-30 test AUPRC of the scan-level probes on final tokens, with
the test prevalence in parentheses. \sig{}~The paired study-bootstrap 95\% CI of the difference to \ctjem{} excludes
0.}
\label{tab:merlin-labels}
\setlength{\tabcolsep}{6pt}
\begin{tabular}{@{}lccc@{}}
\toprule
Finding (prevalence) & \tapjepa{} & VoxelFM & \ctjem{} \\
\midrule
Atherosclerosis (0.941) & 0.994 & 0.994\sig & 0.990 \\
Hepatic steatosis (0.910) & 0.991\sig & 0.985 & 0.983 \\
Thrombosis (0.706) & 0.743 & 0.753 & 0.750 \\
Ascites (0.666) & 0.977 & 0.973 & 0.980 \\
Pleural effusion (0.600) & 0.981 & 0.978\sig & 0.984 \\
Aortic valve calcification (0.511) & 0.914\sig & 0.964 & 0.931 \\
Atelectasis (0.477) & 0.889 & 0.896 & 0.885 \\
Fracture (0.475) & 0.767 & 0.759 & 0.748 \\
Submucosal edema (0.471) & 0.832 & 0.846 & 0.876 \\
Appendicitis (0.453) & 0.758\sig & 0.620 & 0.637 \\
Gallstones (0.374) & 0.618\sig & 0.709\sig & 0.788 \\
Cardiomegaly (0.290) & 0.854 & 0.823 & 0.872 \\
Renal cyst (0.279) & 0.676\sig & 0.584\sig & 0.750 \\
Surgically absent gallbladder (0.278) & 0.970\sig & 0.936\sig & 0.986 \\
Metastatic disease (0.272) & 0.735 & 0.642 & 0.685 \\
Biliary ductal dilation (0.198) & 0.489 & 0.434 & 0.521 \\
Lymphadenopathy (0.193) & 0.547 & 0.494 & 0.527 \\
Abdominal aortic aneurysm (0.177) & 0.659 & 0.511 & 0.633 \\
Anasarca (0.150) & 0.897 & 0.900 & 0.909 \\
Coronary calcification (0.145) & 0.506 & 0.533 & 0.523 \\
Hiatal hernia (0.145) & 0.554\sig & 0.489\sig & 0.622 \\
Osteopenia (0.121) & 0.853 & 0.893 & 0.875 \\
Renal hypodensities (0.083) & 0.261\sig & 0.195\sig & 0.381 \\
Prostatomegaly (0.063) & 0.223 & 0.211 & 0.246 \\
Hydronephrosis (0.051) & 0.382 & 0.110\sig & 0.449 \\
Bowel obstruction (0.051) & 0.642\sig & 0.592\sig & 0.853 \\
Pancreatic atrophy (0.048) & 0.194 & 0.168 & 0.175 \\
Hepatomegaly (0.047) & 0.634 & 0.554\sig & 0.650 \\
Free air (0.046) & 0.295 & 0.475\sig & 0.351 \\
Splenomegaly (0.042) & 0.691\sig & 0.282\sig & 0.767 \\
\midrule
Macro AUPRC & 0.684 & 0.643 & 0.711 \\
\bottomrule
\end{tabular}
\end{table}

\begin{table}[!htbp]
\centering\footnotesize
\caption{\textbf{Consistency across real reconstructions} of held-out CT-RATE acquisitions, all measures. Scan level (1,432 pairs) gives the mean absolute shift of the percentile rank of a scan between the two reconstructions, averaged over 18 findings, for all pairs and for kernel-only pairs, the share of flipped binary decisions and the Spearman correlation of the scores. Feature level (200 pairs, of which VoxelFM may have seen 61 during pretraining) gives same-point retrieval and linear CKA between the token features of the two reconstructions. \sig{}~as in Table~\ref{tab:token}.}
\label{tab:robust}
\setlength{\tabcolsep}{4.5pt}
\begin{tabular}{@{}lcccccc@{}}
\toprule
 & \multicolumn{4}{c}{Scan level} & \multicolumn{2}{c}{Feature level} \\
\cmidrule(lr){2-5}\cmidrule(lr){6-7}
Encoder & rank shift\dn & kernel only\dn & flips (\%)\dn & Spearman\up & retrieval (\%)\up & CKA\up \\
\midrule
VoxelFM & 5.80\sig & 5.32\sig & 4.34\sig & 0.958 & 92.5\sig & 0.947\sig \\
\tapjepa{} & 4.17\sig & 4.33\sig & 3.35\sig & 0.978 & 99.72\sig & 0.977\sig \\
\textbf{\ctjem{} (ours)} & \best{3.23} & \best{3.37} & \best{2.46} & \best{0.985} & \best{99.90} & \best{0.996} \\
\bottomrule
\end{tabular}
\end{table}

\subsection{Ablation runs by finding family and lesion contrast under the view perturbations}
\label{app:lesionbudget}
Table~\ref{tab:ablfam} splits the lung column of Table~\ref{tab:ablations} into the nine finding families. Without
the kernel perturbation or without the slice-thickness perturbation, the AUROC of emphysema, atelectasis or
consolidation and ground glass changed by at most 0.016, while the two seeds of the reference run differ by up to
0.018 in one family. Without dose noise, the AUROC of these three families was lower by 0.016 to 0.018. Without any view difference, emphysema stayed at 0.595 and the other eight families fell by
0.027 to 0.062.

\begin{table}[!htbp]
\centering\footnotesize
\caption{\textbf{Ablation runs by finding family.} Within-organ AUROC\up{} in the lung for the nine ReXGroundingCT finding families, from the final tokens of each run of 20,000 steps on the 451 test scans with the protocol of Table~\ref{tab:ablations}. The mean is the lung column of Table~\ref{tab:ablations}. Paired CIs per family were not computed, and the second seed gives the scale of the training randomness.}
\label{tab:ablfam}
\setlength{\tabcolsep}{2.2pt}
\begin{tabular}{@{}lcccccccccc@{}}
\toprule
 & \rotatebox{60}{Bronchial wall} & \rotatebox{60}{Bronchiectasis} & \rotatebox{60}{Emphysema} & \rotatebox{60}{Septal thickening} & \rotatebox{60}{Micronodules} & \rotatebox{60}{Linear opacity} & \rotatebox{60}{Atel.\ / consolid.} & \rotatebox{60}{Ground glass} & \rotatebox{60}{Nodules or masses} & \rotatebox{60}{Mean} \\
\midrule
\ctjem{} reference & 0.841 & 0.778 & 0.597 & 0.604 & 0.757 & 0.790 & 0.811 & 0.801 & 0.720 & 0.744 \\
second seed & 0.831 & 0.774 & 0.589 & 0.618 & 0.739 & 0.787 & 0.819 & 0.804 & 0.717 & 0.742 \\
\midrule
no pairs or perturbations & 0.788 & 0.748 & 0.595 & 0.568 & 0.730 & 0.728 & 0.757 & 0.756 & 0.666 & 0.704 \\
no reconstruction pairs & 0.834 & 0.778 & 0.598 & 0.598 & 0.754 & 0.779 & 0.810 & 0.798 & 0.730 & 0.742 \\
no thickness perturbation & 0.840 & 0.777 & 0.600 & 0.586 & 0.736 & 0.790 & 0.812 & 0.802 & 0.704 & 0.738 \\
no kernel perturbation & 0.831 & 0.777 & 0.581 & 0.606 & 0.747 & 0.792 & 0.814 & 0.801 & 0.715 & 0.740 \\
no dose noise & 0.813 & 0.769 & 0.581 & 0.584 & 0.719 & 0.774 & 0.794 & 0.783 & 0.707 & 0.725 \\
unperturbed teacher & 0.825 & 0.781 & 0.591 & 0.608 & 0.738 & 0.793 & 0.811 & 0.798 & 0.728 & 0.741 \\
\midrule
no masking & 0.812 & 0.770 & 0.568 & 0.584 & 0.719 & 0.777 & 0.801 & 0.788 & 0.722 & 0.727 \\
masked weight 0.1 & 0.825 & 0.777 & 0.604 & 0.587 & 0.752 & 0.787 & 0.804 & 0.799 & 0.694 & 0.737 \\
heavy masking & 0.818 & 0.768 & 0.568 & 0.577 & 0.733 & 0.752 & 0.792 & 0.778 & 0.677 & 0.718 \\
\bottomrule
\end{tabular}
\end{table}

To measure how far the perturbations hide a focal finding in a single view, the training perturbations of the
reported model, with the noise power spectrum and the native slice thickness of each scan, were applied to crops
around 3,216 annotated lesions from 400 scans per cohort, capped per size bin and lesion type. These
were 964 AbdomenAtlas and 1,127 CancerVerse lesions of held-out scans and 1,125 ReXGroundingCT findings
(micronodules, consolidation, ground glass and nodules) of the test and development scans. Two quantities were
measured, the contrast of a lesion, which is its mean HU minus that of a shell of 1.5 to 6\,mm around it in the same
organ, and its contrast-to-noise ratio (CNR), with the noise taken from the high-pass residual in the shell
(Table~\ref{tab:lesionbudget}). The slice-thickness perturbation lowers the contrast of lesions below 5\,mm by a
median of 12\% to 20\% and leaves lesions of 10\,mm and more nearly unchanged. Kernel blur keeps at least 91\% of the contrast, and sharpening raises it. Noise leaves the mean contrast
unchanged (median retention 1.00, 10th percentile 0.83 to 0.89 for abdominal lesions and 0.98 for lung findings) and
lowers the CNR. Of the lesions with a clean CNR of at least 3, 37\% in AbdomenAtlas, 45\% in CancerVerse and 6\% of
the lung findings in ReXGroundingCT fall below 3 in at least one of two noisy views. Noise is thus the perturbation
that most lowers the voxel-level visibility of a lesion in one view. Two independently perturbed training views of
the same lesion differ in contrast by a median of 3\% to 9\% of the clean contrast and by 14\% to 27\% for lesions
below 5\,mm, and two real reconstructions of the same ReXGroundingCT scans differ by 3\% and 18\%.

\begin{table}[!htbp]
\centering\footnotesize
\caption[Lesion contrast under the view perturbations]{\textbf{Lesion contrast under the view perturbations}, by lesion
size (diameter of the sphere with the volume of the lesion). Thickness gives the median share of the clean lesion
contrast that is kept under the slice-thickness perturbation. CNR${<}3$ gives the share of lesions with a clean CNR
of at least 3 whose CNR falls below 3 in at least one of two noisy views. Two views gives, for ReXGroundingCT, the
median contrast difference between two independently perturbed training views with all perturbations, relative to
the clean contrast, next to the same difference between two real reconstructions of the scan. A denotes
AbdomenAtlas, C CancerVerse and R ReXGroundingCT.}
\label{tab:lesionbudget}
\setlength{\tabcolsep}{4pt}
\begin{tabular}{@{}lcccccccc@{}}
\toprule
 & \multicolumn{3}{c}{Thickness: contrast kept} & \multicolumn{3}{c}{Noise: CNR${<}3$ (\%)} & \multicolumn{2}{c}{Two views, R (\%)} \\
\cmidrule(lr){2-4}\cmidrule(lr){5-7}\cmidrule(lr){8-9}
Size & A & C & R & A & C & R & synthetic & real pairs \\
\midrule
$<$5\,mm & 0.85 & 0.88 & 0.80 & 57 & 49 & 5 & 14 & 18 \\
5--10\,mm & 0.92 & 0.93 & 0.91 & 37 & 47 & 8 & 7 & 7 \\
10--20\,mm & 0.97 & 0.97 & 0.97 & 31 & 36 & 4 & 3 & 3 \\
20--40\,mm & 0.99 & 0.98 & 0.99 & 35 & 45 & 8 & 2 & 2 \\
$\ge$40\,mm & 0.99 & 0.99 & 0.99 & 27 & 52 & 5 & 1 & 2 \\
\midrule
all & 0.96 & 0.97 & 0.97 & 37 & 45 & 6 & 3 & 3 \\
\bottomrule
\end{tabular}
\end{table}

\subsection{Depth of the readout}
\label{app:depth}
Table~\ref{tab:depth} gives the values behind Sec.~\ref{sec:depth}.

\begin{table}[!htbp]
\centering\footnotesize
\caption{\textbf{Depth of the readout.} The residual stream of \ctjem{} after blocks 4 and 8, probed with the protocols of Tables~\ref{tab:token}--\ref{tab:scan}, next to the final tokens. \sig{}~The paired bootstrap 95\% CI of the difference to the final tokens excludes 0 (not computed for the scan-level block, which gives 95\% CIs below the values).}
\label{tab:depth}
\setlength{\tabcolsep}{4pt}
{\normalfont\emph{(a) Dense linear probes (columns as in Table~\ref{tab:token})}}\\[2pt]
\begin{tabular}{@{}lcccccccc@{}}
\toprule
 & Token & Organs & \multicolumn{3}{c}{Lesion / finding AP\up} & \multicolumn{3}{c}{Detection (matched FP rate)\up} \\
\cmidrule(lr){3-3}\cmidrule(lr){4-6}\cmidrule(lr){7-9}
Tokens & (mm) & Dice\up & Atlas & CancerVerse & ReX & Atlas & CancerVerse & ReX \\
\midrule
Final tokens & 16 & 0.514 & 0.535 & 0.608 & 0.123 & 0.244 & 0.309 & 0.208 \\
Block 8 & 16 & 0.520\sig & 0.599\sig & 0.635\sig & 0.124 & 0.299\sig & 0.297 & 0.206 \\
Block 4 & 16 & 0.492\sig & 0.395\sig & 0.555\sig & 0.106\sig & 0.224 & 0.239\sig & 0.199 \\
\bottomrule
\end{tabular}
\\[8pt]
{\normalfont\emph{(b) Within-organ lesion discrimination (columns as in Table~\ref{tab:token})}}\\[2pt]
\begin{tabular}{@{}lccccc@{}}
\toprule
 & \multicolumn{3}{c}{AbdomenAtlas} & CancerVerse & ReXGroundingCT \\
\cmidrule(lr){2-4}
Tokens & kidney\up & liver\up & pancreas\up & mean of 6\up & mean of 9\up \\
\midrule
Final tokens & 0.895 & 0.880 & 0.768 & 0.788 & 0.766 \\
Block 8 & 0.901\sig & 0.900\sig & 0.770 & 0.797 & 0.774 \\
Block 4 & 0.872\sig & 0.885 & 0.740\sig & 0.772 & 0.768 \\
\bottomrule
\end{tabular}
\\[8pt]
{\normalfont\emph{(c) Consistency across real reconstructions (columns as in Table~\ref{tab:robust})}}\\[2pt]
\begin{tabular}{@{}lcccccc@{}}
\toprule
 & \multicolumn{4}{c}{Scan level} & \multicolumn{2}{c}{Feature level} \\
\cmidrule(lr){2-5}\cmidrule(lr){6-7}
Tokens & rank shift\dn & kernel only\dn & flips (\%)\dn & Spearman\up & retrieval (\%)\up & CKA\up \\
\midrule
Final tokens & 3.23 & 3.37 & 2.46 & 0.985 & 99.90 & 0.996 \\
Block 8 & 3.68\sig & 3.89\sig & 2.65 & 0.983 & 99.89 & 0.994\sig \\
Block 4 & 4.59\sig & 4.75\sig & 3.46\sig & 0.973 & 99.82\sig & 0.987\sig \\
\bottomrule
\end{tabular}
\\[8pt]
{\normalfont\emph{(d) Scan-level findings (columns as in Table~\ref{tab:scan})}}\\[2pt]
\begin{tabular}{@{}lcccccc@{}}
\toprule
 & \multicolumn{2}{c}{CT-RATE (18 findings)} & \multicolumn{2}{c}{RAD-ChestCT (external)} & \multicolumn{2}{c}{Merlin-30 (abdomen)} \\
\cmidrule(lr){2-3}\cmidrule(lr){4-5}\cmidrule(lr){6-7}
Tokens & AUROC\up & AUPRC\up & AUROC\up & AUPRC\up & AUROC\up & AUPRC\up \\
\midrule
Final tokens & \vci{0.862}{0.855--0.869} & \vci{0.629}{0.612--0.650} & \vci{0.773}{0.768--0.779} & \vci{0.541}{0.532--0.552} & \vci{0.865}{0.856--0.874} & \vci{0.711}{0.697--0.731} \\
Block 8 & \vci{0.866}{0.858--0.873} & \vci{0.628}{0.611--0.648} & \vci{0.778}{0.773--0.784} & \vci{0.550}{0.542--0.561} & \vci{0.878}{0.868--0.887} & \vci{0.722}{0.709--0.742} \\
Block 4 & \vci{0.848}{0.840--0.855} & \vci{0.589}{0.571--0.610} & \vci{0.741}{0.735--0.747} & \vci{0.488}{0.480--0.500} & \vci{0.857}{0.847--0.866} & \vci{0.672}{0.659--0.694} \\
\bottomrule
\end{tabular}
\end{table}

\subsection{Learned codes}
\label{app:codes-extra}
Table~\ref{tab:ladder} shows where between the backbone and the top-1 code the lesion information of
Sec.~\ref{sec:codes} is lost.

\begin{table}[!htbp]
\centering\footnotesize
\caption[Information from backbone to codes]{\textbf{From backbone to codes} (development data). Within-organ discrimination (AUROC, mean over 3 AbdomenAtlas lesion types and 9 ReXGroundingCT finding families) from the backbone
tokens that feed each code head (block 4, block 8, final tokens) and from three stages of that head, namely its 256-dimensional bottleneck, the 16 largest probabilities of its code
distribution and the top-1 code. The lower rows give the invariance to the reconstruction on 150 real reconstruction
pairs of CT-RATE pretraining scans.}
\label{tab:ladder}
\setlength{\tabcolsep}{4.5pt}
\begin{tabular}{@{}lcccccc@{}}
\toprule
 & \multicolumn{3}{c}{AbdomenAtlas lesions} & \multicolumn{3}{c}{ReXGroundingCT findings} \\
\cmidrule(lr){2-4}\cmidrule(lr){5-7}
Readout (AUROC\up) & depth 4 & depth 8 & depth 12 & depth 4 & depth 8 & depth 12 \\
\midrule
Backbone tokens (block 4 / 8 / final) & 0.823 & 0.837 & 0.828 & 0.751 & 0.767 & 0.757 \\
\quad$\rightarrow$ head bottleneck (256-d) & 0.738 & 0.705 & 0.685 & 0.687 & 0.694 & 0.673 \\
\quad$\rightarrow$ 16 largest code probabilities & 0.658 & 0.641 & 0.627 & 0.638 & 0.643 & 0.627 \\
\quad$\rightarrow$ top-1 code & 0.628 & 0.631 & 0.617 & 0.613 & 0.621 & 0.609 \\
\midrule
\multicolumn{7}{@{}l}{\emph{Invariance across two reconstructions (columns: depth 4 / 8 / 12)}} \\
Backbone token cosine\up & 0.958 & 0.976 & 0.991 & & & \\
Same top-1 code (\%)\up & 88.0 & 89.8 & 90.4 & & & \\
\bottomrule
\end{tabular}
\end{table}

Table~\ref{tab:code-meta} lists the values behind Fig.~\ref{fig:codes}a per dataset. The contrast label of Merlin
is near chance for codes and backbone alike and is not shown.

\begin{table}[!htbp]
\centering\footnotesize
\caption[Scan and token properties in the codes]{\textbf{Scan and token properties in the codes} (reported model).
Chance-corrected balanced accuracy\up{} of a readout per token. For the codes, the readout is a class-balanced table per
top-1 code on all body tokens, and for the backbone a class-balanced logistic regression on up to 128 tokens per
scan. Tokens are balanced per class within 66 cells of body location (App.~\ref{app:protocols}), except for body
position itself, whose classes are 11 cranio-caudal bins of 60\,mm. All readouts use five folds by identifier.}
\label{tab:code-meta}
\setlength{\tabcolsep}{4pt}
\begin{tabular}{@{}llcccccc@{}}
\toprule
 & & \multicolumn{3}{c}{Top-1 code (head)} & \multicolumn{3}{c}{Backbone (block)} \\
\cmidrule(lr){3-5}\cmidrule(lr){6-8}
Property & Dataset & 4 & 8 & 12 & 4 & 8 & final \\
\midrule
\multicolumn{8}{@{}l}{\emph{Content}} \\
Body position & all & 0.23 & 0.21 & 0.19 & 0.63 & 0.64 & 0.62 \\
Contrast phase & CancerVerse & 0.06 & 0.19 & 0.19 & 0.61 & 0.71 & 0.67 \\
Sex & Merlin & 0.11 & 0.10 & 0.10 & 0.33 & 0.59 & 0.45 \\
Sex & CancerVerse & 0.10 & 0.09 & 0.09 & 0.41 & 0.75 & 0.59 \\
Age (tertiles) & Merlin & 0.04 & 0.04 & 0.04 & 0.25 & 0.35 & 0.27 \\
Age (tertiles) & CancerVerse & 0.03 & 0.03 & 0.02 & 0.23 & 0.31 & 0.25 \\
\midrule
\multicolumn{8}{@{}l}{\emph{Source dataset at matched body position}} \\
Chest & CT-RATE vs.\ NLST & 0.10 & 0.14 & 0.12 & 0.81 & 0.99 & 0.97 \\
Abdomen & Merlin, CancerVerse, AbdomenAtlas & 0.08 & 0.09 & 0.09 & 0.52 & 0.54 & 0.46 \\
\midrule
\multicolumn{8}{@{}l}{\emph{Acquisition}} \\
Kernel (soft / sharp) & NLST & 0.02 & 0.03 & 0.03 & 0.65 & 0.59 & 0.50 \\
Kernel (soft / sharp) & CT-RATE & 0.03 & 0.03 & 0.03 & 1.00 & 0.98 & 0.94 \\
Slice thickness & NLST & 0.01 & 0.02 & 0.02 & 0.51 & 0.45 & 0.34 \\
Slice thickness & CT-RATE & 0.01 & 0.00 & 0.01 & 0.46 & 0.50 & 0.39 \\
Slice thickness & Merlin & 0.02 & 0.02 & 0.02 & 0.70 & 0.58 & 0.39 \\
Noise level (tertiles) & NLST & 0.04 & 0.04 & 0.04 & 0.52 & 0.47 & 0.41 \\
Noise level (tertiles) & CT-RATE & 0.04 & 0.04 & 0.04 & 0.64 & 0.64 & 0.61 \\
Noise level (tertiles) & Merlin & 0.03 & 0.03 & 0.03 & 0.20 & 0.15 & 0.12 \\
Scanner vendor & NLST & 0.02 & 0.03 & 0.03 & 0.35 & 0.42 & 0.35 \\
Scanner vendor & CT-RATE & 0.04 & 0.05 & 0.05 & 0.82 & 0.98 & 0.96 \\
Scanner vendor & Merlin & 0.02 & 0.02 & 0.02 & 0.72 & 0.59 & 0.41 \\
Tube voltage & Merlin & 0.03 & 0.02 & 0.02 & 0.61 & 0.52 & 0.36 \\
\bottomrule
\end{tabular}
\end{table}

The readout of Table~\ref{tab:code-meta} uses the top-1 code of one token, and Table~\ref{tab:scanhist} pools the
top-1 codes of all body tokens of a scan into a histogram. From this histogram, kernel and vendor are predicted well above chance (0.56
and 0.57 for the kernel, 0.89 for the vendor in CT-RATE). For seven of the twelve tasks, the lower bound of the CI
lies above a control that uses only the body locations covered by a scan (kernel in both datasets, vendor in NLST
and CT-RATE, slice thickness in NLST and CT-RATE, noise level in Merlin). The small acquisition information of a
single code therefore adds up over the tokens of a scan. A readout of the 16 largest code probabilities of a token
was not computed for these properties.

\begin{figure}[!htbp]
  \centering
  \includegraphics[width=\linewidth]{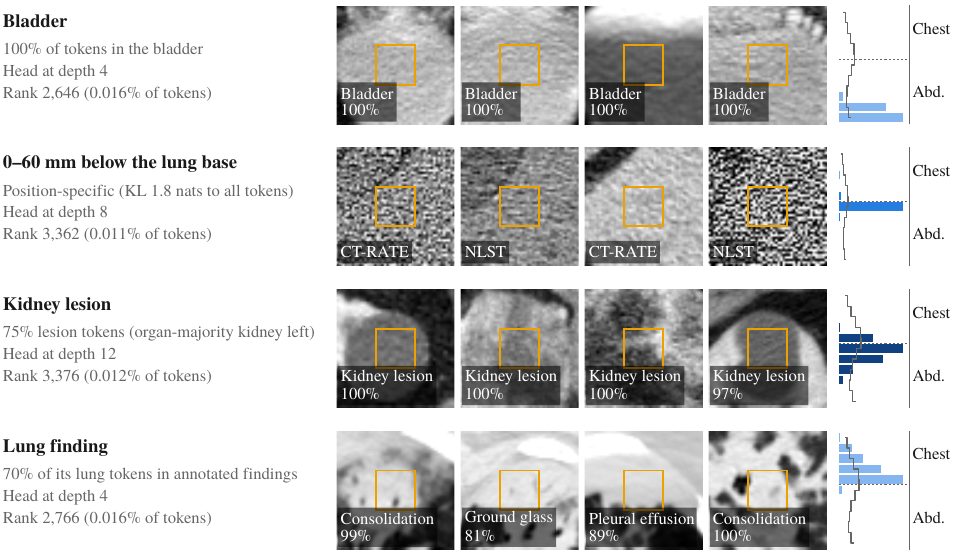}
  \caption{\textbf{Examples of codes.} Four codes chosen by fixed rules over all codes, each with four tokens from
different patients that the reference annotation confirms (organ or lesion filling at least half of the token, or the
modal position bin of the code). The tiles are axial
48$\times$48\,mm crops with the token outlined, next to the cranio-caudal profile of the code relative to the lung
base (bars, with the profile of all tokens as a line). Ranks and token shares refer to the pretraining scans. Image
credits are given in App.~\ref{app:imagecredits}.}
  \label{fig:gallery}
\end{figure}

During training, the global regularizer keeps the code usage of a batch nearly uniform, with about 4,030 of 4,096
effective codes at step 125,000. On whole scans of a single cohort the usage is narrower (2,200 to 2,900 effective
codes), because each body region uses only a part of the codes while a training batch pools all regions and
datasets. At step 125,000, lesion tokens and healthy tokens of AbdomenAtlas received their top-1 code at depth 12
with a mean probability of 0.69 and 0.72, compared with 0.14 and 0.27 at step 5,000. Larger lesions more often
received pathology-enriched or pathology-dominated codes, with 92\%, 77\% and 64\% shared codes for AbdomenAtlas lesions
of 10 to 20\,mm, 20 to 40\,mm and at least 40\,mm. Fig.~\ref{fig:gallery} shows four codes with example tokens.

\begin{table}[!htbp]
\centering\footnotesize
\caption{\textbf{Acquisition properties from the codes of a whole scan.} Chance-corrected balanced accuracy\up{} for the reported model and the head at depth 12, with the scans, labels and folds of Table~\ref{tab:code-meta}. The per-token columns repeat the readouts of Table~\ref{tab:code-meta}. The per-scan columns give a class-balanced logistic regression on the square root of the histogram of the top-1 codes of all body tokens of a scan, with the 95\% CI of a bootstrap over scans, and the same classifier on the histogram of the scan over the 66 cells of body location, which contains no code. The two per-scan columns pool thousands of tokens and are not comparable with the per-token columns.}
\label{tab:scanhist}
\setlength{\tabcolsep}{5pt}
\begin{tabular}{@{}llcccc@{}}
\toprule
 & & \multicolumn{2}{c}{Per token} & \multicolumn{2}{c}{Per scan} \\
\cmidrule(lr){3-4}\cmidrule(lr){5-6}
Property & Dataset & top-1 code & backbone & location only & code histogram \\
\midrule
Kernel (soft / sharp) & NLST & 0.03 & 0.50 & 0.29 & 0.57 (0.47--0.67) \\
Kernel (soft / sharp) & CT-RATE & 0.03 & 0.94 & 0.36 & 0.56 (0.45--0.66) \\
Slice thickness & NLST & 0.02 & 0.34 & 0.06 & 0.30 (0.25--0.36) \\
Slice thickness & CT-RATE & 0.01 & 0.39 & 0.16 & 0.25 (0.19--0.31) \\
Slice thickness & Merlin & 0.02 & 0.39 & 0.45 & 0.38 (0.26--0.48) \\
Noise level (tertiles) & NLST & 0.04 & 0.41 & 0.17 & 0.25 (0.15--0.34) \\
Noise level (tertiles) & CT-RATE & 0.04 & 0.61 & 0.33 & 0.40 (0.31--0.49) \\
Noise level (tertiles) & Merlin & 0.03 & 0.12 & $-$0.03 & 0.20 (0.10--0.29) \\
Scanner vendor & NLST & 0.03 & 0.35 & 0.09 & 0.35 (0.32--0.40) \\
Scanner vendor & CT-RATE & 0.05 & 0.96 & 0.54 & 0.89 (0.83--0.95) \\
Scanner vendor & Merlin & 0.02 & 0.41 & 0.40 & 0.41 (0.30--0.52) \\
Tube voltage & Merlin & 0.02 & 0.36 & 0.25 & 0.25 (0.13--0.37) \\
\bottomrule
\end{tabular}
\end{table}

\subsection{Test scans unseen by the compared encoders}
\label{app:exposure}
No test scan is in the pretraining pool of \ctjem{}, while probe training scans can be, as for the other encoders.
The pretraining membership of \tapjepa{} was checked scan by scan. None of the CT-RATE validation, Merlin validation
and test, ReXGroundingCT test or CancerVerse scans was used, and RAD-ChestCT is external to all three encoders. The
split of \tapjepa{} holds out a different fifth of AbdomenAtlas, so 727 of the 916 AbdomenAtlas test scans of the
dense probes and most AbdomenAtlas scans of the within-organ analysis were in its pretraining set, without labels.
VoxelFM used only the official training splits of CT-RATE and Merlin, so the scan-level test sets are unseen by it.
Of the 451 ReXGroundingCT test scans, 37 come from the training split of CT-RATE, from patients held out from the
pretraining of \ctjem{} and \tapjepa{}, and may have been seen by VoxelFM. Likewise, 61 of the 200 reconstruction
pairs of the feature-level consistency analysis (Sec.~\ref{sec:robust}) come from such patients. AbdomenAtlas
aggregates public collections, among them KiTS, LiTS and the Medical Segmentation Decathlon, that partly overlap the
sources of VoxelFM, among them C4KC-KiTS and AbdomenCT-1K, and this exposure cannot be quantified without its case
lists. Any such exposure favors the comparator.

Table~\ref{tab:exposure} repeats the AbdomenAtlas evaluation on the 189 test scans outside the pretraining set of
\tapjepa{}. For organ Dice, lesion AP and detection sensitivity, the ranking is unchanged and
the margins of \ctjem{} over \tapjepa{} are at least as
large as on the full test set. On the organ-specific subsets, the within-organ AUROC
margins over \tapjepa{} remain positive (0.06 to 0.07). The
values of \tapjepa{} change little (organ Dice 0.315, compared with 0.322 on all scans). On the 414 ReXGroundingCT
test scans from the CT-RATE validation split, which no encoder has seen, the results keep their pattern, with a
finding AP of 0.144 for \ctjem{}, 0.143 for VoxelFM and 0.120 for \tapjepa{}, a detection sensitivity of 0.219, 0.179
and 0.248 and a within-organ AUROC of 0.777, 0.780 and 0.745.

\begin{table}[!htbp]
\centering\footnotesize
\caption{\textbf{AbdomenAtlas, test scans outside the pretraining set of \tapjepa{}.} The dense probes use 189 of
the 916 test scans. The within-organ columns use the 37 to 84 lesion-positive scans per organ outside its
pretraining set and are descriptive. Probes and readouts are those of Table~\ref{tab:token}, fitted as before.
\sig{}~The paired bootstrap 95\% CI of the difference to \ctjem{} excludes 0.}
\label{tab:exposure}
\setlength{\tabcolsep}{4pt}
\begin{tabular}{@{}lcccccc@{}}
\toprule
 & Organs & Lesion & Detection & \multicolumn{3}{c}{Within organ (AUROC\up)} \\
\cmidrule(lr){5-7}
Encoder & Dice\up & AP\up & (matched FP)\up & kidney & liver & pancreas \\
\midrule
VoxelFM & 0.399\sig & 0.053\sig & 0.093\sig & 0.812 & 0.837 & 0.652 \\
\tapjepa{} & 0.315\sig & 0.327\sig & 0.157\sig & 0.840 & 0.806 & 0.676 \\
\textbf{\ctjem{} (ours)} & \best{0.508} & \best{0.563} & \best{0.247} & \best{0.912} & \best{0.870} & \best{0.732} \\
\bottomrule
\end{tabular}
\end{table}

\subsection{VoxelFM with native input}
\label{app:native}
Running VoxelFM on the original files with its own loader (native input) instead of the canonical volumes gives the
same conclusions. Organ Dice is 0.404, lesion AP is 0.204, 0.431 and 0.138 on AbdomenAtlas, CancerVerse and
ReXGroundingCT, detection sensitivity is 0.129, 0.131 and 0.159, and within-organ AUROC is 0.825, 0.865 and 0.690
for kidney, liver and pancreatic lesions of AbdomenAtlas. The ordering of VoxelFM and \ctjem{} depends on the input for several finding
families. For
emphysema, VoxelFM reaches an AUROC of 0.644 with the canonical and 0.552 with the native input, compared with 0.581
for \ctjem{} (Table~\ref{tab:e2t-full}). On ReXGroundingCT, the finding AP of VoxelFM with native input does not
differ significantly from that of \ctjem{} (0.138 and 0.123, 95\% CI of the difference $-0.008$ to 0.038), and its
detection sensitivity is lower (0.159 and 0.208, 95\% CI of the difference $-0.068$ to $-0.032$). A geometry check on
20 scans per dataset confirmed the mapping between native and canonical voxels. After mapping, the native and
canonical intensities correlate with a Pearson $r$ of at least 0.99995 and differ by at most 0.09\,HU on average,
whereas the same check after a shift of 5\,mm gives an $r$ of 0.56 to 0.66.

\section{Image sources}
\label{app:imagecredits}
The CT images in Fig.~\ref{fig:overview} and Fig.~\ref{fig:views} are synthetic and come from no dataset. The
images in Fig.~\ref{fig:qual}a are from AbdomenAtlas~3.0 \citep{bassi2025radgpt,li2024abdomenatlas}, cropped,
windowed and overlaid by the authors. The upper scan originates from KiTS19 \citep{heller2019kits19data} (\href{https://creativecommons.org/licenses/by-nc-sa/4.0/}{CC BY-NC-SA 4.0}) and the lower
scan from the pancreas task of the Medical Segmentation Decathlon \citep{antonelli2022msd,simpson2019msd} (\href{https://creativecommons.org/licenses/by-sa/4.0/}{CC BY-SA 4.0}). The images in Fig.~\ref{fig:gallery} are from
AbdomenAtlas~3.0 \citep{bassi2025radgpt}, originally from the Medical Segmentation Decathlon
\citep{antonelli2022msd}, KiTS \citep{heller2019kits19data} and TotalSegmentator
\citep{wasserthal2023totalsegmentator}, from CT-RATE \citep{hamamci2024ctrate} (\href{https://creativecommons.org/licenses/by-nc-sa/4.0/}{CC BY-NC-SA 4.0}) and from NLST
\citep{nlst2011,nlst2013tcia} (\href{https://creativecommons.org/licenses/by/4.0/}{CC BY 4.0}), with finding labels from ReXGroundingCT \citep{rexgroundingct2025}, cropped and
windowed by the authors.

\end{document}